\documentclass[reprint,
superscriptaddress,
preprintnumbers,
 amsmath,amssymb,
 aps,
prd,
twocolumn,
tightenlinefs,
]{revtex4-2}

\usepackage{graphicx}
\usepackage{dcolumn}
\usepackage{bm}

\usepackage{amsmath,amssymb}
\usepackage{booktabs}
\usepackage{siunitx}
\usepackage{multirow}
\usepackage{float}
\usepackage{rotating}
\usepackage{array}
\usepackage{adjustbox}
\usepackage{subcaption}
\usepackage{xcolor}
\colorlet{BLUE}{blue}
\usepackage{tikz}
\usepackage{pifont}
\usepackage{csquotes}
\usepackage[colorlinks=true,linkcolor=black,citecolor=black,urlcolor=black]{hyperref}
\usepackage{orcidlink}
\usepackage{caption}
\usepackage{lineno}

\usepackage{changes}
\usepackage[normalem]{ulem}
\newif\ifreviewmarks
\reviewmarkstrue
\DeclareRobustCommand{\RevDel}[1]{\ifreviewmarks{\sout{#1}}\fi}
\setaddedmarkup{\textcolor{blue}{#1}}

\usepackage{ragged2e}

\newcommand{\PreliminaryMark}{\textcolor[gray]{0.55}{\rmfamily Preliminary}}

\newcommand{\ReviewLegend}{\includegraphics[width=\textwidth]{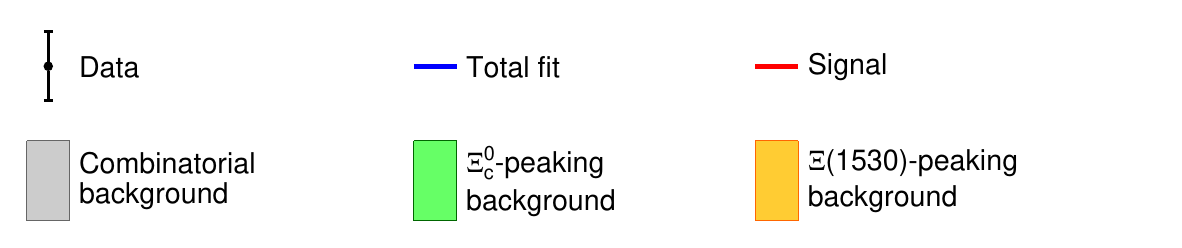}}

\newcommand{\LabeledFitPanel}[4]{\begin{tikzpicture}[inner sep=0pt,outer sep=0pt]
    \node[anchor=south west] (panel) at (0,0) {#1};
    \begin{scope}[x={(panel.south east)},y={(panel.north west)}]
      \coordinate (labelorigin) at (.239,#4);
      \node[anchor=north west,yshift=-5.5pt] at (labelorigin)
        {{\rmfamily\fontsize{8}{9.5}\selectfont #2}};
      \node[anchor=north west,yshift=-16.5pt] at (labelorigin)
        {{\rmfamily\fontsize{6.8}{8}\selectfont $\lum_{\mathrm{int}}=#3\,\mathrm{fb}^{-1}$}};
      \node[anchor=north west,yshift=-29.5pt] at (labelorigin)
        {\rmfamily\fontsize{7}{8}\selectfont
         \ifreviewmarks{Preliminary}\else\PreliminaryMark\fi};
    \end{scope}
  \end{tikzpicture}}

\newcommand{\lum}{{\cal L}}

\newcommand{\Xic}{\Xi_{c}^{0}}

\newcommand{\Xii}{\Xi(1530)^{-}}
\newcommand{\Xin}{\Xi(1530)^{0}}

\newcommand{\pip}{\pi^+}

\begin{document}

%\linenumbers

\preprint{\vbox{\hbox{   }
        \hbox{Belle II Preprint: 2026-024}
        \hbox{KEK Preprint: 2026-21}
        }
}

\vspace*{1\baselineskip}

\title{
Measurements of the branching fractions of
\texorpdfstring{$\bm{\Xic \to \Xii\pi^+}$}{Xi(c)0 -> Xi(1530)- pi+}
and \texorpdfstring{$\bm{\Xic \to \Xin\pi^0}$}{Xi(c)0 -> Xi(1530)0 pi0}
at Belle and Belle~II
}

  \author{M.~Abumusabh\,\orcidlink{0009-0004-1031-5425}}
  \author{I.~Adachi\,\orcidlink{0000-0003-2287-0173}}
  \author{A.~Aggarwal\,\orcidlink{0000-0002-5623-3896}}
  \author{J.~K.~Ahn\,\orcidlink{0000-0002-5795-2243}}
  \author{Y.~Ahn\,\orcidlink{0000-0001-6820-0576}}
  \author{H.~Aihara\,\orcidlink{0000-0002-1907-5964}}
  \author{M.~Akdag\,\orcidlink{0009-0004-3728-1077}}
  \author{N.~Akopov\,\orcidlink{0000-0002-4425-2096}}
  \author{A.~Akram\,\orcidlink{0000-0003-0198-5852}}
  \author{S.~Alghamdi\,\orcidlink{0000-0001-7609-112X}}
% ...
\collaboration{The Belle and Belle II Collaborations}

\begin{abstract}

We report the first observations of the Cabibbo-allowed decays
$\Xi_c^0 \to \Xii \pi^+$ and $\Xi_c^0 \to \Xin \pi^0$.
The analysis uses data samples corresponding to integrated luminosities of
983~fb$^{-1}$ and 573~fb$^{-1}$ collected with the Belle and Belle~II detectors,
respectively, at the KEKB and SuperKEKB asymmetric-energy $e^+e^-$ colliders.
We measure the branching-fraction ratios
$\mathcal{B}(\Xic \to \Xii\pip)/\mathcal{B}(\Xic \to \Xi^{-}\pi^{+})= (10.8\pm0.8\pm0.5)\%$
and $\mathcal{B}(\Xic \to \Xin \pi^0)/\mathcal{B}(\Xic \to \Xi^{-}\pi^{+})= (5.8 \pm 0.8 \pm 0.4)\%$.
Using the world-average value of
$\mathcal{B}(\Xic \to \Xi^{-}\pi^{+})$, we obtain the branching fractions
$\mathcal{B}(\Xic \to \Xii\pip) = (1.55 \pm 0.12 \pm 0.08 \pm 0.30) \times 10^{-3}$
and
$\mathcal{B}(\Xic \to \Xin \pi^0) = (8.2 \pm 1.2 \pm 0.6 \pm 1.6) \times 10^{-4}.  $
The first and second uncertainties are statistical and systematic, respectively,
while the third arises from the uncertainty in $\mathcal{B}(\Xic \to \Xi^{-}\pi^{+})$.
The branching fraction for the charged mode is approximately twice that for the
neutral mode, in agreement with the expectation based on approximate isospin symmetry.
\end{abstract}

\maketitle

\section{INTRODUCTION}
Factorization-based approaches provide a successful description of many two-body
nonleptonic $B$-meson decays, particularly color-allowed decays containing an
energetic light meson~\cite{beneke2000factorization,beneke2003qcd}.
Their application to charmed-baryon decays is less straightforward because internal
$W$-emission and $W$-exchange amplitudes can generate important nonfactorizable
contributions~\cite{cheng2022charmed}. Measurements of charmed-baryon decay rates
therefore provide sensitive tests of models of these amplitudes.

Table~\ref{tab:predictions_models} summarizes theoretical calculations for the branching
fractions $\mathcal{B}(\Xi_c^0\to\Xi(1530)^-\pi^+)$ and
$\mathcal{B}(\Xi_c^0\to\Xi(1530)^0\pi^0)$ from phenomenological models that include
$W$-exchange contributions and from analyses based on approximate $SU(3)$ flavor
symmetry. The spread among these calculations reflects their different treatments of
nonfactorizable amplitudes and motivates experimental input to discriminate among
the theoretical descriptions.
All of these calculations respect isospin symmetry and therefore give
$\mathcal{B}(\Xi_c^0\to\Xi(1530)^-\pi^+)\simeq
2\mathcal{B}(\Xi_c^0\to\Xi(1530)^0\pi^0)$; therefore, the absolute scale of
the two rates, rather than their ratio, provides the principal discrimination
among the theoretical descriptions.

\begin{table*}[htbp]
    \caption{\justifying
Theoretical calculations for the branching fractions of
$\Xi_c^{0} \to \Xi(1530)^{-}\pi^{+}$ and
$\Xi_c^{0} \to \Xi(1530)^{0}\pi^{0}$ decays, in units of $10^{-3}$.
The approaches used are the pole model~\cite{xu1992nonleptonic}, the spectator quark model with $W$
exchange (SQM+WE)~\cite{korner1992exclusive}, the $SU(3)$ flavor irreducible-representation amplitude approach
($SU(3)_F$-IRA)~\cite{sharma19973}, and the $SU(3)$ flavor-symmetry schemes with equal masses
($SU(3)_F$-em)~\cite{geng2019charmed} or physical masses ($SU(3)_F$-pm)~\cite{geng2019charmed}.
The values have been updated using
$\tau(\Xi_c^{0})=(150.0\pm1.7)\,\mathrm{fs}$ and
$\mathcal{B}(\Xi_c^{0}\to\Xi^{-}\pi^{+})=(1.43\pm0.27)\%$
from the 2026 edition of the Review of Particle Physics~\cite{ParticleDataGroup:2022pth}.}
    \label{tab:predictions_models}
    \centering
    \begin{tabular}{llll}
        \toprule
        \toprule
        Reference & Approach
        & $10^{3}\times\mathcal{B}(\Xic\to\Xi(1530)^{-}\pi^{+})$
        & $10^{3}\times\mathcal{B}(\Xic\to\Xi(1530)^{0}\pi^{0})$ \\
        \midrule

        Xu, Kamal~\cite{xu1992nonleptonic}
        & pole model
        & $3.30\pm0.04$
        & $1.65\pm0.02$ \\

        K{\"o}rner, Kr{\"a}mer~\cite{korner1992exclusive}
        & SQM+WE
        & $7.69$
        & $3.84$ \\

        Sharma, Verma~\cite{sharma19973}
        & $SU(3)_F$-IRA
        & $5.50\pm2.20$
        & $2.86\pm1.10$ \\

        Geng \textit{et al}.~\cite{geng2019charmed}
        & $SU(3)_F$-em
        & $1.83\pm0.16$
        & $0.95\pm0.08$ \\

        Geng \textit{et al}.~\cite{geng2019charmed}
        & $SU(3)_F$-pm
        & $2.22\pm0.40$
        & $1.11\pm0.16$ \\
        \bottomrule
        \bottomrule
    \end{tabular}
\end{table*}

Here, we report the first observations of
$\Xi_c^0\to\Xi(1530)^-\pi^+$ and $\Xi_c^0\to\Xi(1530)^0\pi^0$ and measure
their branching fractions relative to that of the normalization channel
$\Xi_c^0\to\Xi^-\pi^+$. Using the world-average value of
$\mathcal{B}(\Xi_c^0\to\Xi^-\pi^+)$~\cite{ParticleDataGroup:2022pth}, we convert the measured ratios to absolute
branching fractions.
Charge-conjugate modes are implied throughout this article.

We reconstruct the $\Xi_c^0\to\Xi(1530)^-\pi^+$ decay via
$\Xi(1530)^-\to\Xi^0\pi^-$ and $\Xi(1530)^-\to\Xi^-\pi^0$, referred to as modes~1
and~2, respectively. We reconstruct the $\Xi_c^0\to\Xi(1530)^0\pi^0$ decay via
$\Xi(1530)^0\to\Xi^-\pi^+$ and refer to it as mode~3. We reconstruct candidates in
all signal and normalization channels via the relevant $\Xi\pi$ decay chains,
with $\Xi^0\to\Lambda\pi^0$, $\Xi^-\to\Lambda\pi^-$, and
$\Lambda\to p\pi^-$.

Neutral pions and displaced hyperon decays in the signal chains lead to
relatively low efficiencies and sizable combinatorial backgrounds. We apply
channel-specific selections to the normalization and signal modes. We obtain the
normalization yields from fits to the $\Xi^-\pi^+$ invariant-mass distributions and
extract the signal contributions from simultaneous fits to the two-dimensional
invariant-mass distributions of the $\Xi\pi$ and $\Xi\pi\pi$ systems. The
two-dimensional fit separates the signal from backgrounds
that peak in only one of the two invariant-mass distributions.

The remainder of this article is organized as follows. Section~II describes
the Belle and Belle~II detectors, Sec.~III presents the data and simulated samples,
Sec.~IV details the reconstruction and selection, Sec.~V describes the signal
extraction and branching-fraction measurements, Sec.~VI discusses systematic
uncertainties, and Sec.~VII summarizes the results.

\section{Belle and Belle II detectors}

The Belle detector~\cite{BelleDetector,BelleAchievements} operated from 1999 to 2010 at the interaction point (IP) of the KEKB asymmetric-energy
$e^{+}e^{-}$ collider~\cite{KEKBOverview,KEKBAchievements}. The Belle detector was a large solid-angle magnetic spectrometer
that consisted of a silicon vertex detector, a 50-layer central drift chamber (CDC), an array of aerogel threshold
Cherenkov counters, a barrel-like arrangement of time-of-flight scintillation counters, and an electromagnetic
calorimeter (ECL) made of CsI(Tl) crystals. The ECL was located inside a superconducting solenoid coil that
provided a 1.5~T magnetic field. The iron flux return outside the coil was instrumented to detect
$K_L^0$ mesons and identify muons.

SuperKEKB~\cite{SuperKEKB}, an upgrade of KEKB, hosts the Belle~II detector~\cite{BelleIITDR} at its IP.
Belle~II combines components retained from Belle with upgraded and newly built subsystems.
The new vertex detector includes two inner layers of pixel sensors and four outer layers of double-sided
silicon microstrip sensors. During part of the data-taking period used in this analysis, the
second pixel layer covered one sixth of the azimuthal angle; the complete second layer was used for the
later data-taking period. A new CDC surrounding the vertex detector is used to measure the momenta of
charged particles. A time-of-propagation detector in the barrel and an aerogel ring-imaging Cherenkov
detector in the forward endcap provide information for the identification of charged particles, supplemented
by ionization energy loss measurements in the CDC.
The ECL readout electronics were upgraded to accommodate the higher beam backgrounds.
Belle~II retains the superconducting solenoid and iron flux return from Belle. Some of the resistive-plate
chambers in the muon and $K_L^0$ detection system were replaced with plastic scintillator modules.

\section{DATA AND SIMULATION SAMPLES}

We use Belle data collected at or near the
$\Upsilon(1S)$, $\Upsilon(2S)$, $\Upsilon(3S)$, $\Upsilon(4S)$, and
$\Upsilon(5S)$ resonances and Belle~II data collected at or near the
$\Upsilon(4S)$ resonance and at $10.75~\mathrm{GeV}$. The corresponding
integrated luminosities are $983~\mathrm{fb}^{-1}$~\cite{BelleAchievements}
and $573~\mathrm{fb}^{-1}$~\cite{desyLuminosity}, respectively. Throughout
this article, c.m. denotes the $e^+e^-$ center-of-mass frame, and quantities
carrying the superscript c.m. are evaluated in this frame.

Monte Carlo (MC) simulated samples are used to optimize the event selection,
determine reconstruction efficiencies, construct the probability density functions
used to extract the signal yields, and study possible backgrounds. For each
experiment, $10^6$ $e^+e^-\to c\bar c$ events are simulated for the normalization
mode and each signal mode using {\sc Pythia6}~\cite{sj2001ostrand}
for Belle and {\sc Kkmc}~\cite{jadach2000precision} interfaced with
{\sc Pythia8}~\cite{sjostrand2015introduction} for Belle~II. One of the
charm quarks is required to hadronize into a $\Xi_c^0$ baryon.

Inclusive MC samples corresponding to integrated luminosities
four times those of the Belle and Belle~II data for
$\Upsilon(1S,~2S,~3S)$ decays, $\Upsilon(4S)\to B\bar{B}$,
$\Upsilon(5S)\to B_{(s)}^{(*)}\bar{B}_{(s)}^{(*)}$, and
$e^{+}e^{-}\to q\bar{q}$~($q=u,~d,~s,~c$) processes are simulated.

The $\Xi_c^0$ decay chains are generated with \textsc{Evtgen}~\cite{lange2001evtgen}
using a phase-space model, and the same generator is used for subsequent unstable-hadron decays.
Final-state radiation is simulated with {\sc Photos}~\cite{barberio1994photos}, and the
Belle and Belle~II detector responses are simulated with {\sc Geant3}~\cite{brun1984geant} and
{\sc Geant4}~\cite{agostinelli2003nucl}, respectively. The run-dependent beam
background is accounted for by overlaying background data recorded under the
corresponding beam conditions on the simulated events.

The Belle~II analysis software framework {\sc basf2} is used to reconstruct
Belle and Belle~II data~\cite{Kuhr:2018lps}. Belle data are converted to the
{\sc basf2} data format using B2BII~\cite{gelb2018b2bii}. For each experiment, the
data and corresponding simulated samples are processed with the same reconstruction
chain and analysis selection.

\section{Selection criteria}

We reconstruct and select the normalization and signal modes using
channel-specific requirements optimized with
the Punzi figure of merit~\cite{punzi2003sensitivity},
$\epsilon/(5/2+\sqrt{N_{\rm bkg}})$, corresponding to a target
significance of $5\sigma$, where $\epsilon$ and $N_{\rm bkg}$
are the signal efficiency and background event yield obtained
in simulated samples.
For modes~1 and~2, we use the signal regions
$2.44<M(\Xic)<2.50~\text{GeV}/c^{2}$ and
$1.505<M(\Xi(1530))<1.565~\text{GeV}/c^{2}$ to optimize the figure of merit.
For mode~3, the corresponding regions are
$2.41<M(\Xic)<2.51~\text{GeV}/c^{2}$ and
$1.503<M(\Xi(1530))<1.563~\text{GeV}/c^{2}$.

To select tracks originating from the interaction region, we require their impact parameters
relative to the IP to be less than $0.5~\mathrm{cm}$ in magnitude transverse to the
$z$-axis and less than $2.0~\mathrm{cm}$ in magnitude along it. Tracks from $\Lambda$
and $\Xi^-$ decays are exempt from these requirements. For both detectors, the $z$-axis lies
along the solenoid axis, with the positive direction along the electron beam.
All charged-particle candidates must have a laboratory-frame polar angle between
$17^\circ$ and $150^\circ$.
We distinguish between hadron hypotheses using likelihood ratios defined as
$R(h/h') = \mathcal{L}(h)/(\mathcal{L}(h) + \mathcal{L}(h'))$, where
$\mathcal{L}(h)$ denotes the likelihood of the charged track being identified as a
hadron $h$, with $h = p, K,$ or $\pi$ as appropriate.
Both experiments use measurements of specific ionization in the CDC to construct these likelihoods.
Belle also uses time-of-flight measurements and the response of the aerogel threshold Cherenkov counters.
Belle~II uses information from the barrel time-of-propagation detector and the forward ring-imaging
Cherenkov detector, supplemented by measurements of specific ionization in the silicon strip detector
when available.
For the pion selections, we require
$R(\pi/K){>}0.6$ and $R(\pi/p){>}0.6$.
The corresponding pion-identification efficiencies range from $85\%$ to $96\%$,
while the probabilities for kaons or protons to be misidentified as pions range from
$1\%$ to $5\%$ over the relevant momentum and polar-angle ranges.
\par The \(\pi^{+}\) candidates in modes 1 and 2 originate from the \(\Xic\) and therefore tend to have
higher momenta, whereas the \(\pi^{+}\) candidate in mode 3 originates from
the \(\Xin\) and tends to have a lower momentum. We therefore require the c.m.-frame
momentum of the $\pi^+$ candidate to exceed $0.55$ and $0.75~\mathrm{GeV}/c$ in
modes~1 and~2, respectively, and to be below $0.65~\mathrm{GeV}/c$ in mode~3 to suppress background.

We reconstruct neutral-pion candidates from pairs of photon candidates
selected from energy deposits in the ECL. We require the photon energy to exceed
$30~(30)~\text{MeV}$ in the ECL barrel region
($-0.63 < \cos\theta < 0.85$), $50~(80)~\text{MeV}$ in the forward endcap
($0.85 < \cos\theta < 0.98$), and $50~(60)~\text{MeV}$ in the backward endcap
($-0.91 < \cos\theta < -0.63$) for Belle (Belle~II), where $\theta$ is the polar
angle in the laboratory frame. We further select photon candidates using two
photon-level boosted-decision-tree classifiers~\cite{cheema2024belle2} to reject
clusters from fake-photon candidates and beam backgrounds. For Belle (Belle~II),
the signal efficiencies of these photon-classifier requirements for modes~1, 2,
and~3 are approximately $86\%\,(98\%)$, $83\%\,(99\%)$, and $94\%\,(99\%)$,
respectively.

Using the selection criteria of
Ref.~\cite{belle2024measurementsbranchingfractionsxic0toxi0pi0}, including the
requirements on the daughter $\Lambda$ and pion candidates, we reconstruct
$\Xi^{0}\to\Lambda\pi^{0}$ in mode~1 and $\Xi^{-}\to\Lambda\pi^{-}$ in the
normalization mode and modes~2 and~3. We perform a
kinematic fit to each $\Xi^{-}$ or $\Xi^{0}$ decay chain, including all subsequent
decay products~\cite{krohn2020global}. In each fit, we constrain the $p\pi^{-}$ mass
to the known $\Lambda$ mass and, for $\Xi^{0}$ candidates, additionally constrain
the diphoton mass to the known $\pi^{0}$ mass~\cite{ParticleDataGroup:2022pth}.
The regions for the $\Xi^{-}$ and $\Xi^{0}$ candidates are defined by
$|M(\Lambda\pi^{-})-M_{\Xi^{-}}|{<}6~\text{MeV}/c^{2}$
(corresponding to a $\pm3\sigma$ interval)
and
$|M(\Lambda\pi^{0})-M_{\Xi^{0}}|{<}7~\text{MeV}/c^{2}$
(corresponding to a $\pm2.2\sigma$ interval),
respectively, where $\sigma$ denotes the corresponding
$M(\Lambda\pi^{-})$ or $M(\Lambda\pi^{0})$ resolution obtained from signal MC simulation.
Here, $M(\Lambda\pi^{-})$ and $M(\Lambda\pi^{0})$ denote the reconstructed invariant masses
of the $\Lambda\pi^{-}$ and $\Lambda\pi^{0}$ systems, respectively, while
$M_{\Xi^{-}}$ and $M_{\Xi^{0}}$ denote the corresponding known masses~\cite{ParticleDataGroup:2022pth}.
The same notation convention is used throughout this article.

For modes 2 and 3, the $\pi^{0}$ signal region is defined as
$|M(\gamma\gamma)-M_{\pi^{0}}|{<}11.6~\text{MeV}/c^{2}$, corresponding to a
$\pm2\sigma$ interval.
The c.m.-frame momentum of each $\pi^{0}$ candidate is required to exceed
$0.2$ and $0.55~\text{GeV}/c$ in modes 2 and 3, respectively.

We form $\Xi_c^0$ candidates by combining the selected intermediate-state
candidates with the pion produced directly in the corresponding $\Xi_c^0$ decay.
We perform a kinematic fit to each mode's complete decay chain, with mass
constraints on all intermediate resonances except the $\Xi(1530)^{0,-}$ states.
To suppress backgrounds, especially those from $B$-meson decays, we require the
scaled momentum to be $x_p>0.6$, with
$x_p=p^{\mathrm{c.m.}}_{\Xi_c^0}/p_{\max}$, where
$p_{\max}=\sqrt{E_{\rm beam}^2-M_{\Xi_c^0}^2c^4}/c$,
$p^{\mathrm{c.m.}}_{\Xi_c^0}$ is the c.m.-frame momentum of the candidate,
and $E_{\rm beam}$ is the c.m.-frame beam energy.

For the Belle (Belle~II) samples, the fractions of events
containing more than one candidate in modes 1, 2, and 3 are
4.2\% (2.8\%), 5.2\% (4.1\%), and 4.6\% (2.6\%), respectively.
For events containing more than one candidate, we retain the candidate with
the smallest ratio of the kinematic-fit $\chi^2$ to the number of degrees of freedom.
Among simulated signal events with multiple candidates, this procedure selects the correct
candidate in 97\% (98\%), 97\% (97\%), and 97\% (98\%) of events in modes~1, 2, and~3,
respectively, for Belle (Belle~II).
The efficiencies of the full reconstruction and selection requirements are
summarized in Table~\ref{tab:efficiencies}.

\begin{table*}[htbp]
\centering
\caption{\justifying
Efficiencies (\%) of the full reconstruction and selection requirements,
including data-to-simulation corrections.
The quoted uncertainties are due to the finite simulated-sample sizes.
The uncertainties associated with the data-to-simulation corrections are
described in Sec.~\ref{sec:sys}.}
\label{tab:efficiencies}
\begin{tabular}{lcc}
\toprule
\toprule
\multicolumn{3}{c}{Efficiency [\%]} \\
\midrule
Decay mode & Belle & Belle~II \\
\midrule
$\Xi_c^0\to\Xi^-\pi^+$ & $9.87\pm0.03$ & $9.80\pm0.03$ \\
Mode 1 & $1.22\pm0.01$ & $2.02\pm0.01$ \\
Mode 2 & $1.48\pm0.01$ & $1.76\pm0.01$ \\
Mode 3 & $4.00\pm0.02$ & $4.03\pm0.02$ \\
\bottomrule
\bottomrule
\end{tabular}
\end{table*}

\section{Measurements of branching fractions}
\label{sec:brf}

\subsection{Normalization-mode fit}

\begin{figure*}[t]
    \centering
    \begin{subfigure}[b]{1.\columnwidth}
        \centering
        \LabeledFitPanel{\includegraphics[width=\linewidth]{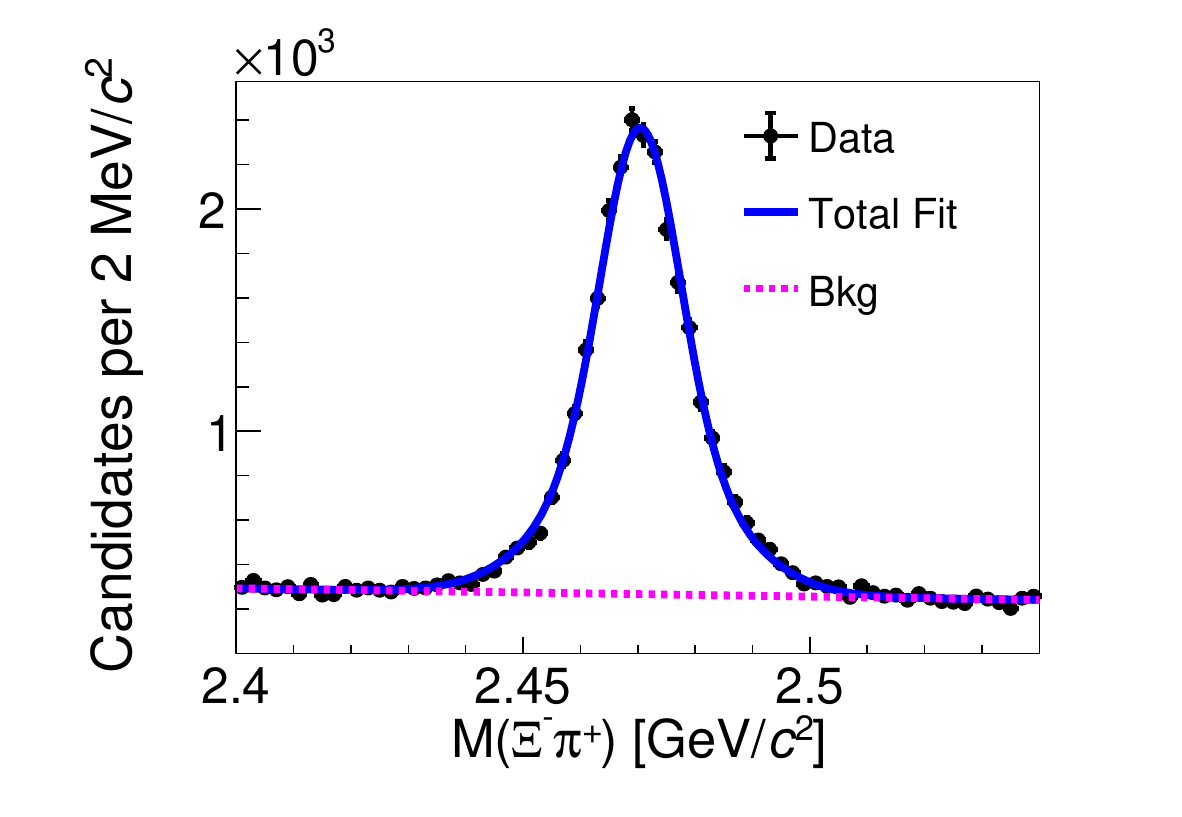}}{Belle}{983}{.900}
        \label{img:Xipi_data_belle}
    \end{subfigure}
    \hfill
    \begin{subfigure}[b]{1.\columnwidth}
        \centering
        \LabeledFitPanel{\includegraphics[width=\linewidth]{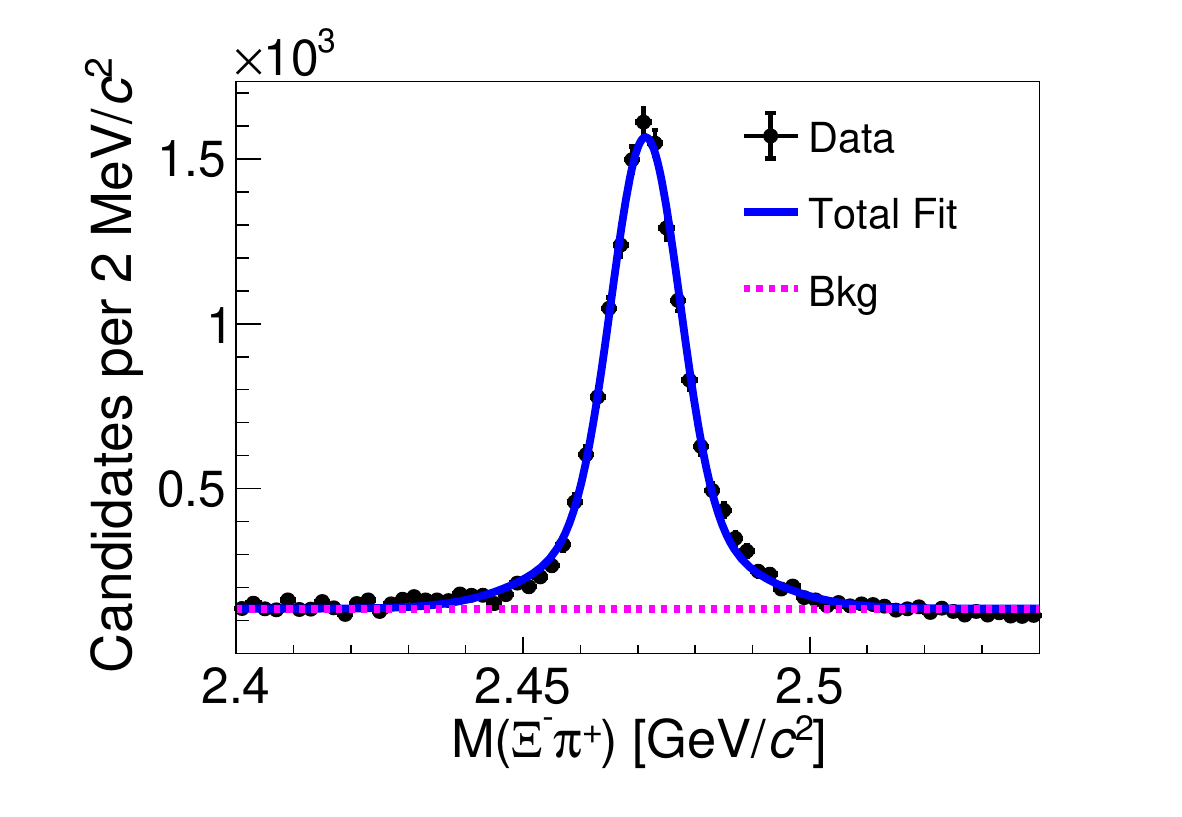}}{Belle~II}{573}{.900}
        \label{img:Xipi_data_belle2}
    \end{subfigure}

    \caption{\justifying
        The \(\Xi^- \pi^+\) invariant mass spectra for \(\Xi_c^0\)
    candidates from the Belle (left) and Belle~II (right) data samples.
    The markers with error bars represent the  data,
    the solid blue lines indicate the total fits,
    and the dashed pink lines show the fitted background shapes.
    }
    \label{img:Xipi_data}
\end{figure*}

After the event selection, the $\Xi^{-}\pi^{+}$ invariant mass distributions
for the normalization mode $\Xi_c^{0} \to \Xi^{-}\pi^{+}$ and the corresponding fits are shown in
Fig.~\ref{img:Xipi_data}.
Separate unbinned extended maximum-likelihood fits are performed for the
Belle and Belle~II data samples to determine the normalization-mode yields,
denoted by $N^{\mathrm{exp}}_{\rm norm}$, where ``exp'' labels Belle or Belle~II.
For the normalization mode $\Xi_c^{0} \to \Xi^{-}\pi^{+}$, the signal
probability density function (PDF) is modeled with a double-Gaussian
function, while the combinatorial background is described by a
second-order Chebyshev polynomial. All parameters of the signal and
combinatorial-background shapes are allowed to float independently in
the two fits.
The fitted yields are
$N^\text{Belle}_{\rm norm}=23{,}430\pm230$ and
$N^\text{Belle II}_{\rm norm}=13{,}390\pm210$.

\subsection{Signal extraction and branching-fraction ratios}

\begin{figure*}[htbp]
    \centering
    \begin{subfigure}[b]{0.7\textwidth}
     \centering
        \ReviewLegend
        \label{img:Xic_leg_mock_data_b1}
    \end{subfigure}
    \centering
    \begin{subfigure}[b]{0.49\textwidth}
     \centering
        \LabeledFitPanel{\includegraphics[width=\linewidth]{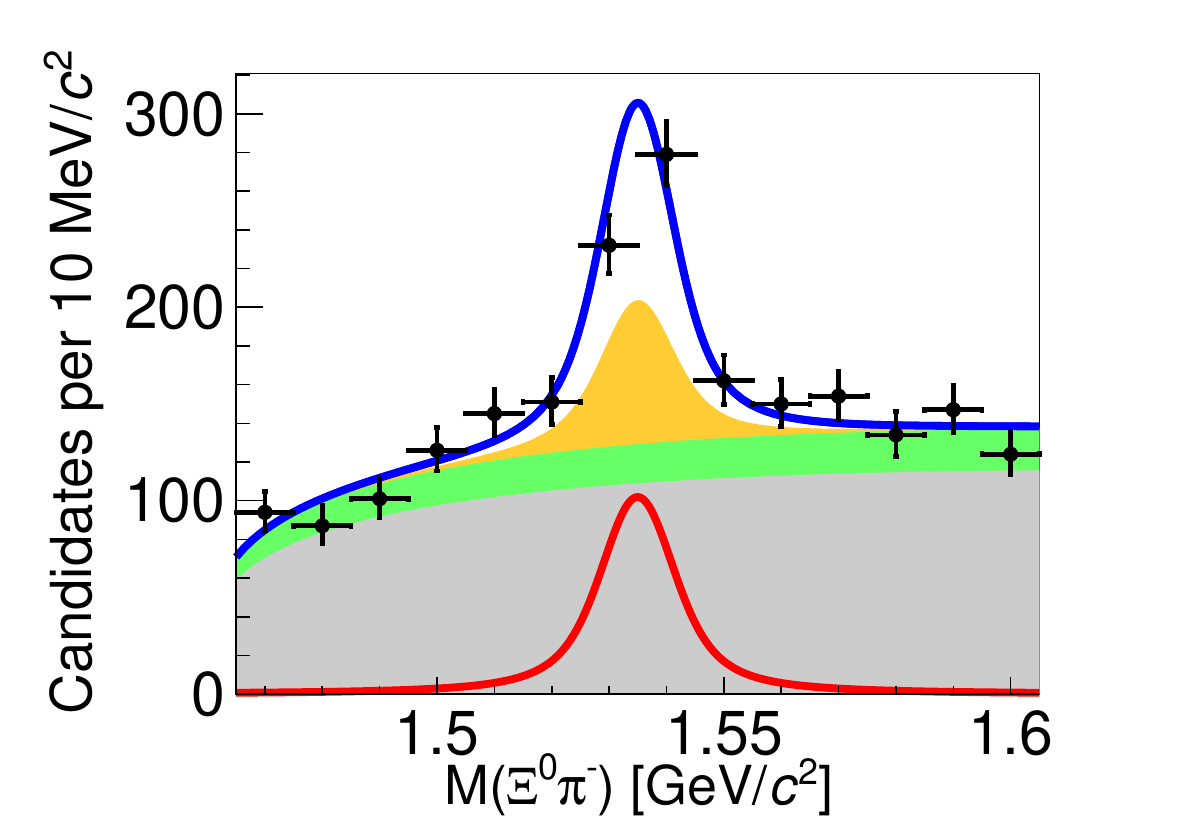}}{Belle}{983}{.910}
        \label{img:Xic_1model_mock_data_b1}
    \end{subfigure}
    \hfill
    \begin{subfigure}[b]{0.49\textwidth}
        \centering
        \LabeledFitPanel{\includegraphics[width=\linewidth]{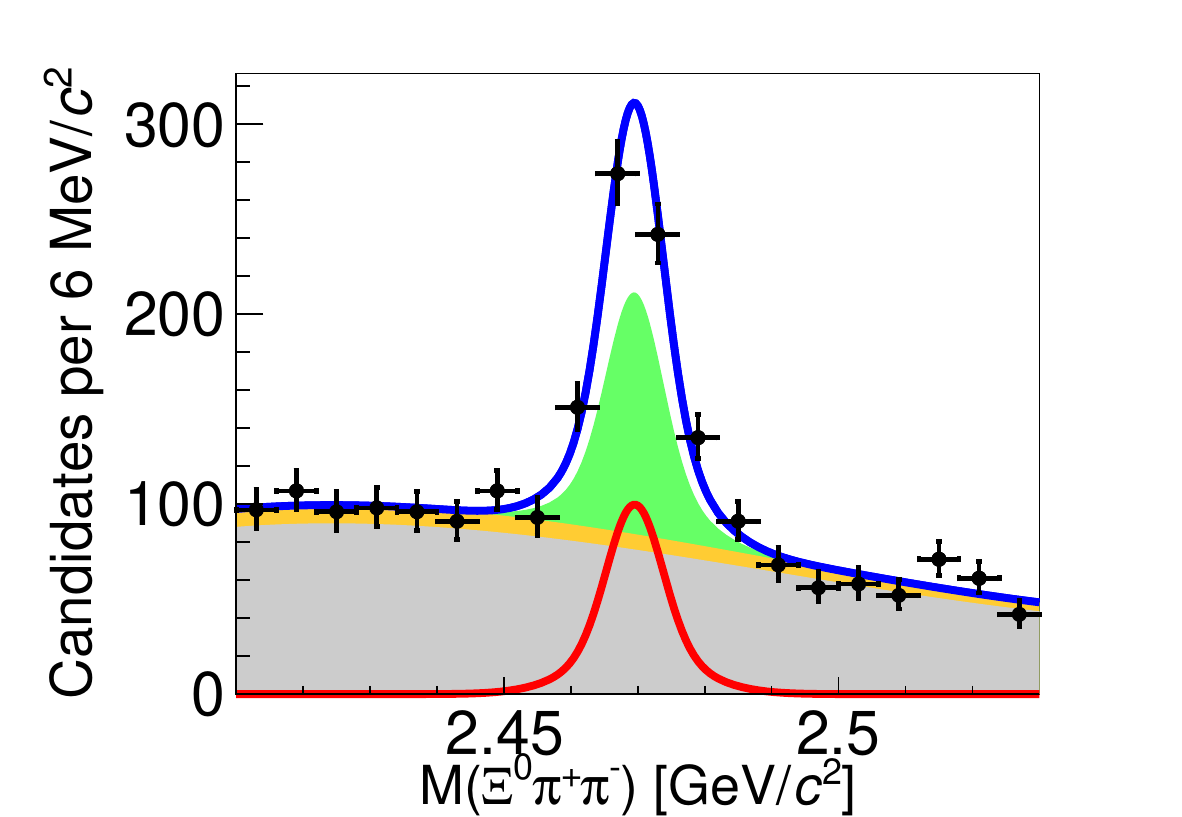}}{Belle}{983}{.910}
        \label{img:Xi1530_1model_mock_data_b1}
    \end{subfigure}
    \centering
    \begin{subfigure}[b]{0.49\textwidth}
            \centering
        \LabeledFitPanel{\includegraphics[width=\linewidth]{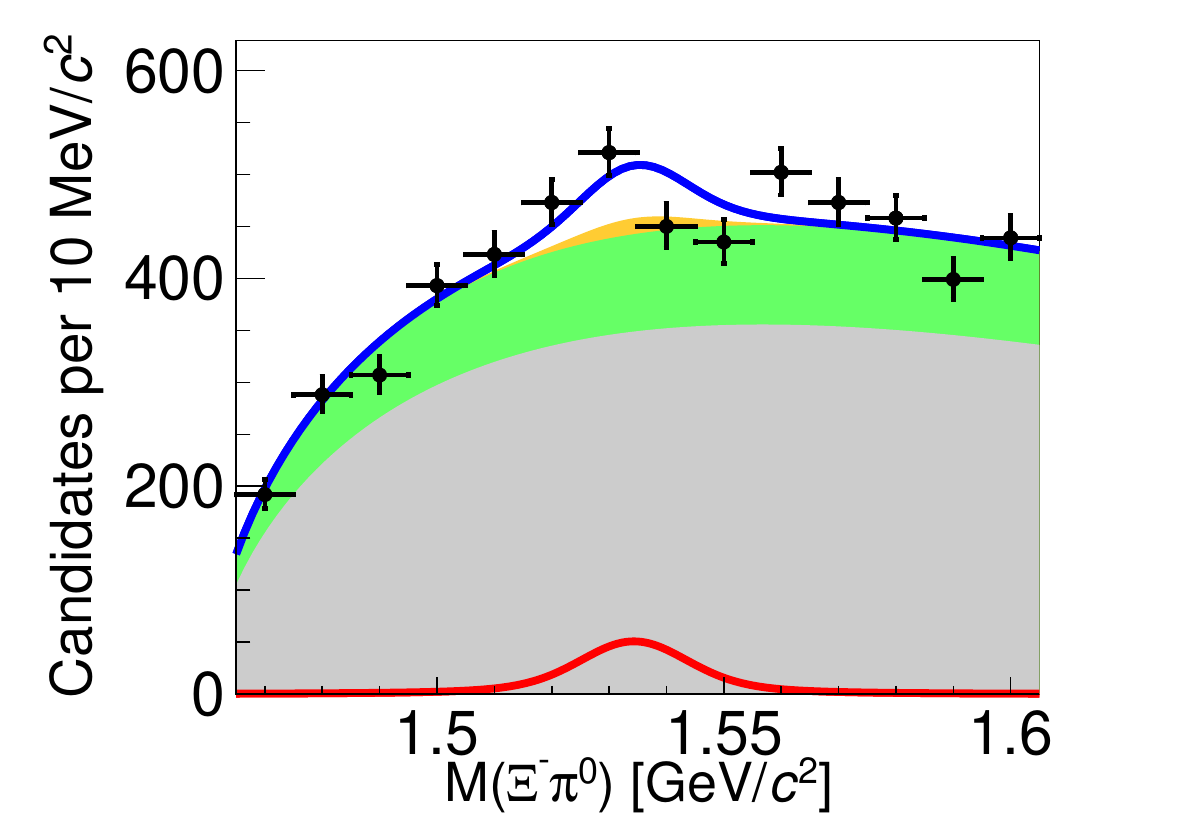}}{Belle}{983}{.950}
        \label{img:Xic_2model_mock_data_b1}
    \end{subfigure}
    \hfill
    \begin{subfigure}[b]{0.49\textwidth}
      \centering
        \LabeledFitPanel{\includegraphics[width=\linewidth]{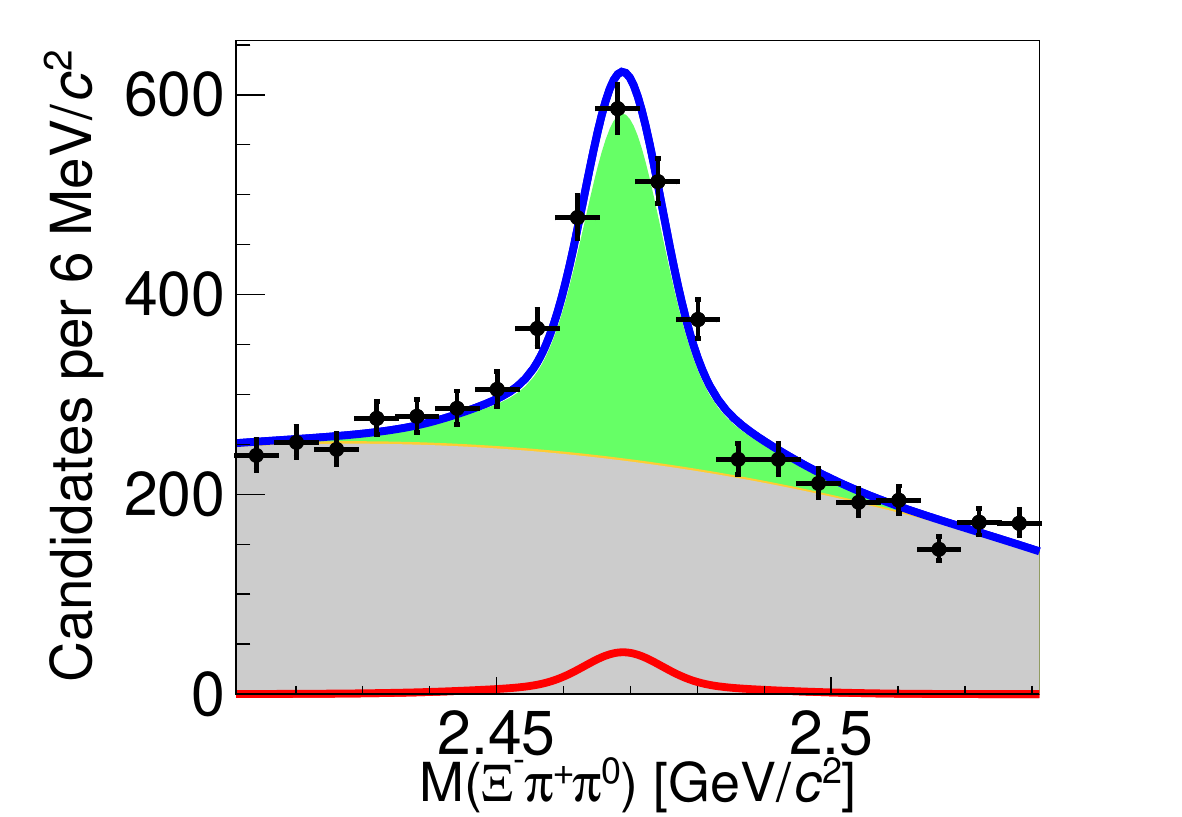}}{Belle}{983}{.950}
        \label{img:Xi1530_2model_mock_data_b1}
    \end{subfigure}
       \centering
    \begin{subfigure}[b]{0.49\textwidth}
      \centering
        \LabeledFitPanel{\includegraphics[width=\linewidth]{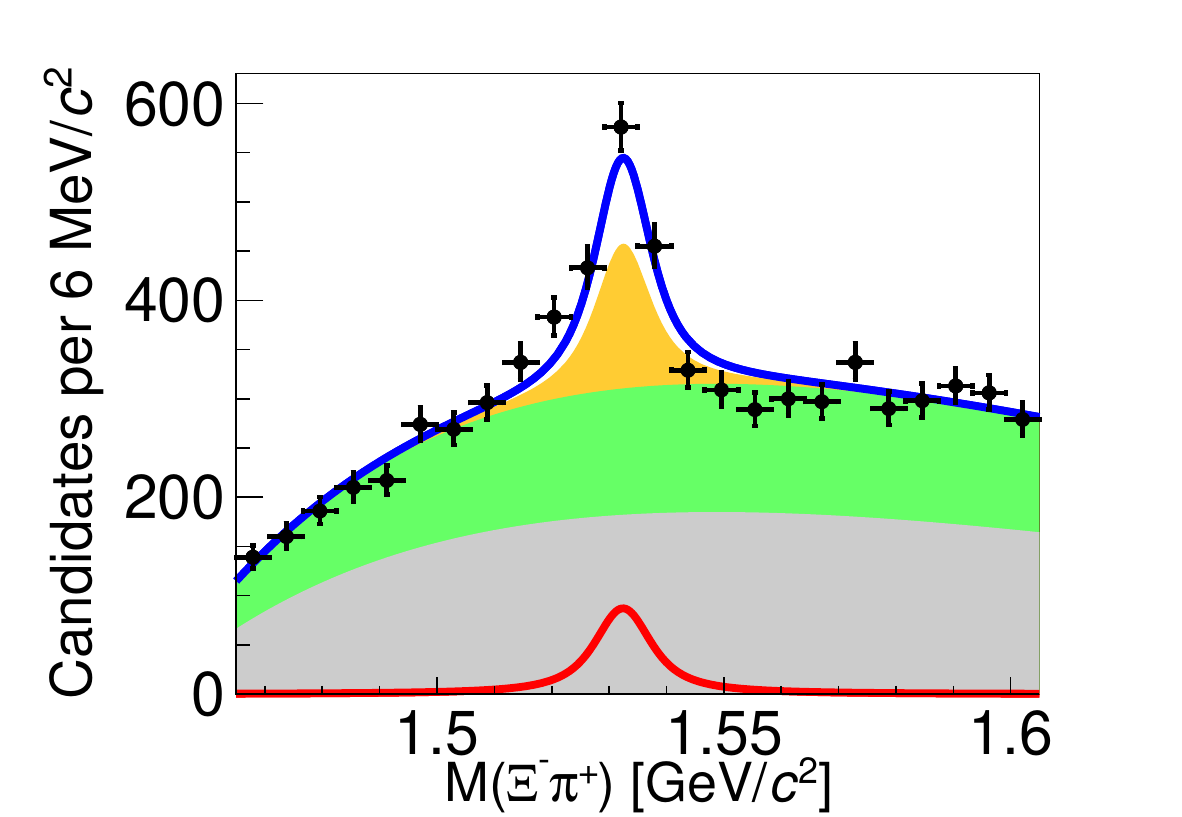}}{Belle}{983}{.910}
        \label{img:Xic_3model_mock_data_b1}
    \end{subfigure}
    \hfill
    \begin{subfigure}[b]{0.49\textwidth}
        \centering
        \LabeledFitPanel{\includegraphics[width=\linewidth]{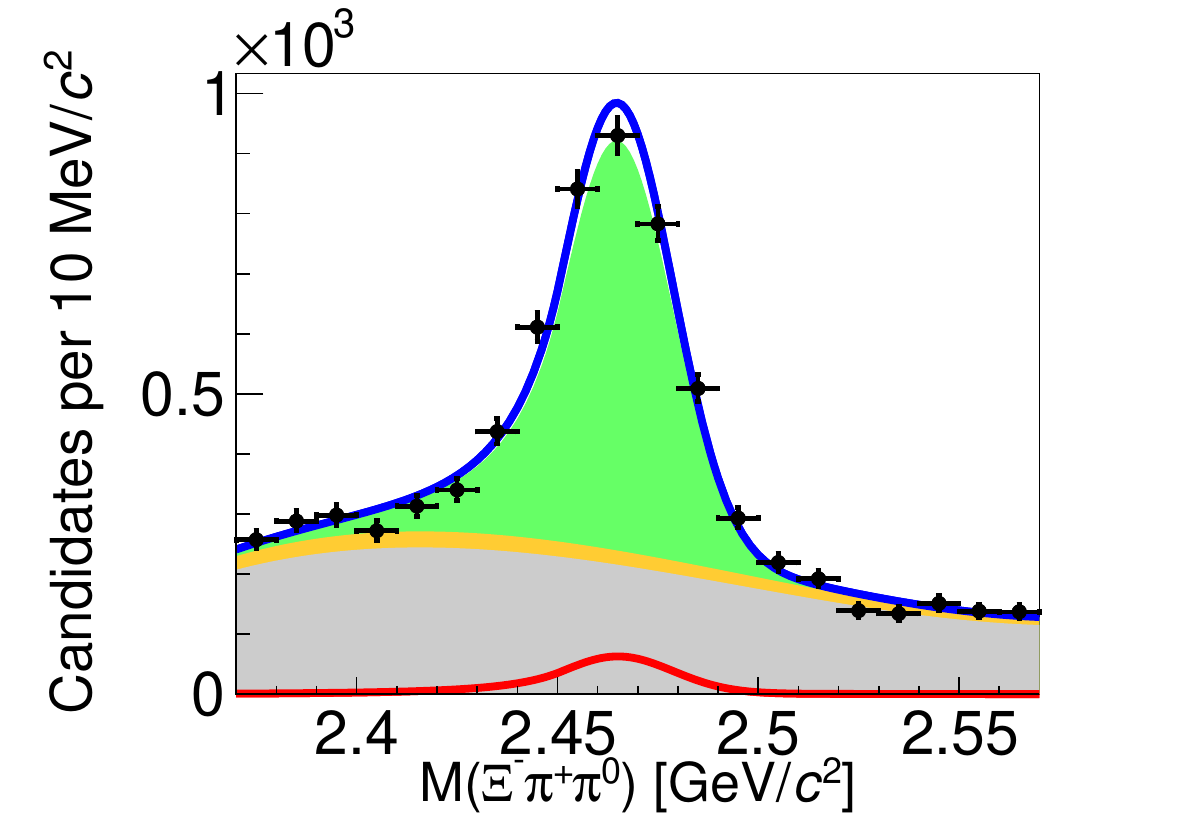}}{Belle}{983}{.910}
        \label{img:Xi1530_3model_mock_data_b1}
    \end{subfigure}
    \caption{\justifying
Distributions of the (left column) $M(\Xi\pi)$ and (right column)
$M(\Xi\pi\pi)$ variables in the Belle data sample, with fit projections
overlaid. The  top,  middle, and  bottom  rows correspond to modes 1,  {2, and 3,
respectively}.
The markers with error bars represent the data.
The solid blue and red curves show the total fit and the signal component, respectively.
The stacked gray, green, and yellow areas show the combinatorial background, which peaks
in neither mass distribution, the background that peaks only in $M(\Xi\pi\pi)$,
and the background that peaks only in $M(\Xi\pi)$, respectively.
}
    \label{img:unbinned_fit_mock_data_b1}
\end{figure*}

\begin{figure*}[htbp]
     \centering
    \begin{subfigure}[b]{0.7\textwidth}
     \centering
        \ReviewLegend
        \label{img:Xic_leg_mock_data_b2}
    \end{subfigure}
    \centering
    \begin{subfigure}[b]{0.49\textwidth}
     \centering
        \LabeledFitPanel{\includegraphics[width=\linewidth]{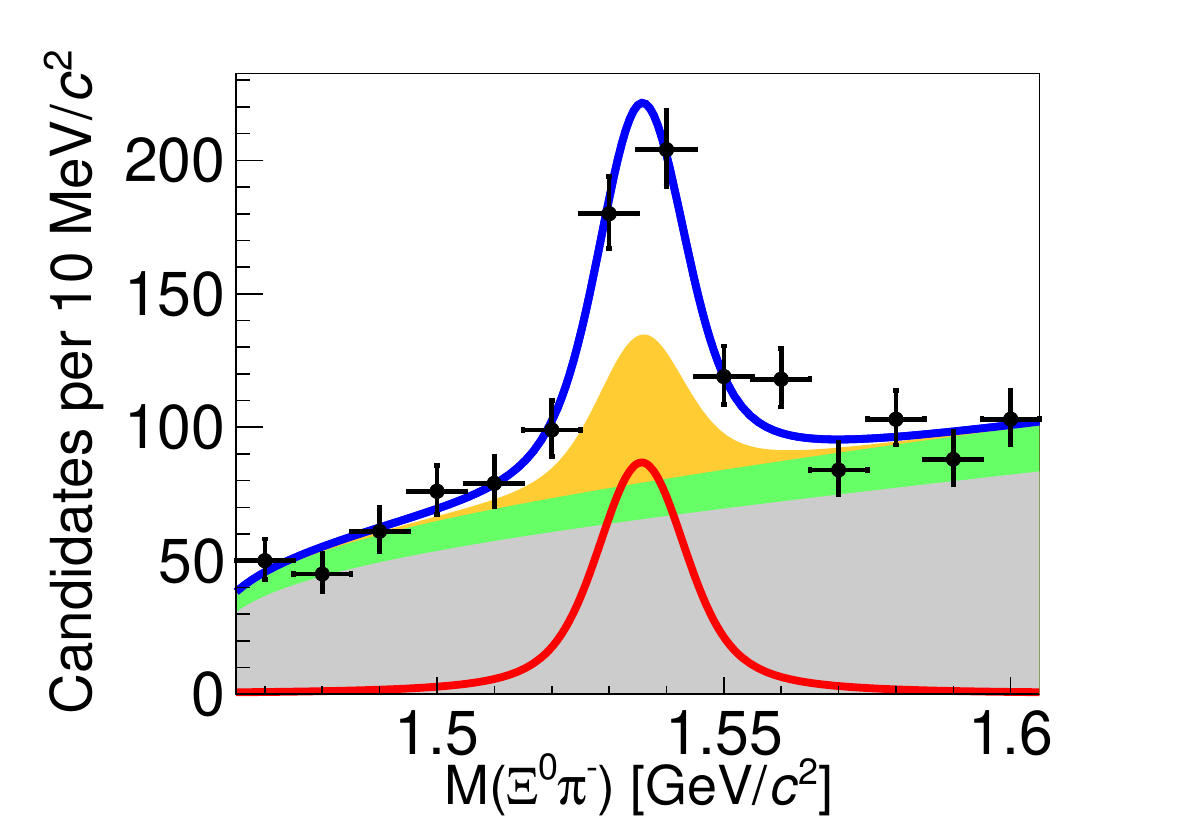}}{Belle~II}{573}{.910}
        \label{img:Xic_1model_mock_data_b2}
    \end{subfigure}
    \hfill
    \begin{subfigure}[b]{0.49\textwidth}
        \centering
        \LabeledFitPanel{\includegraphics[width=\linewidth]{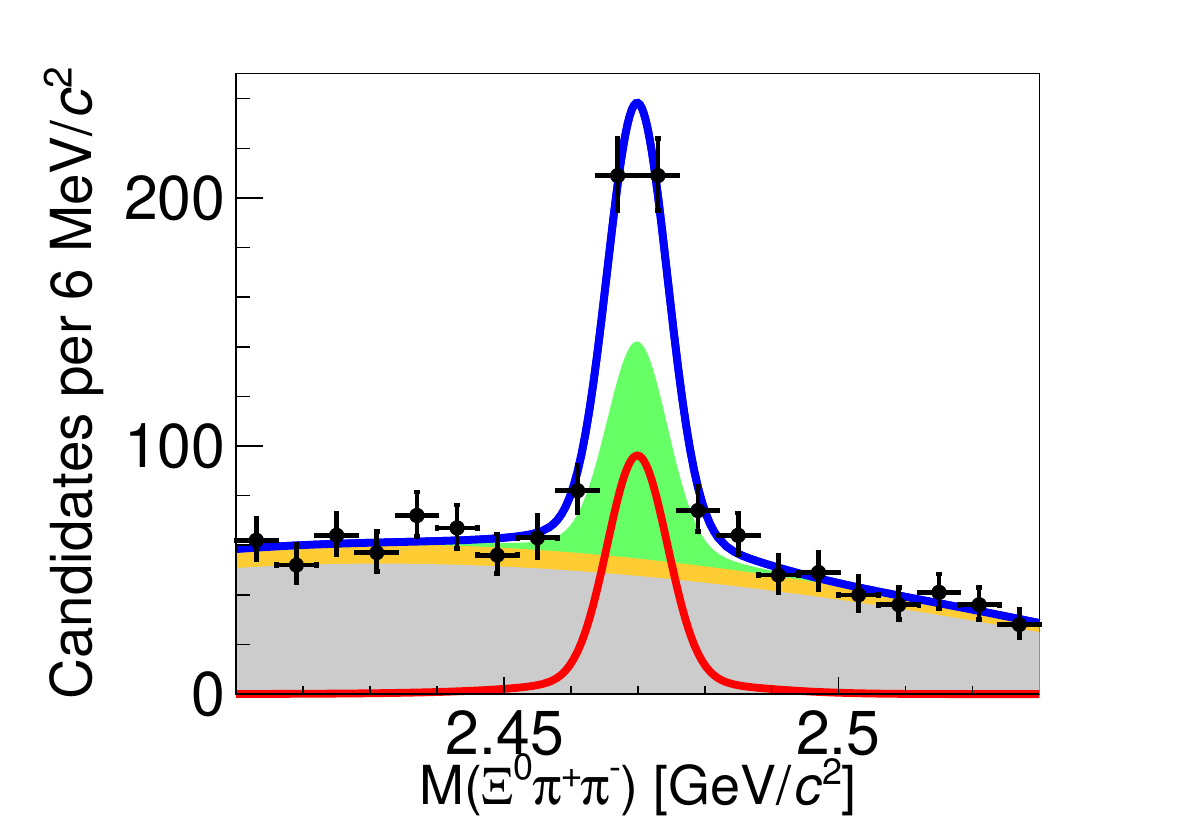}}{Belle~II}{573}{.910}
        \label{img:Xi1530_1model_mock_data_b2}
    \end{subfigure}
    \centering
    \begin{subfigure}[b]{0.49\textwidth}
            \centering
        \LabeledFitPanel{\includegraphics[width=\linewidth]{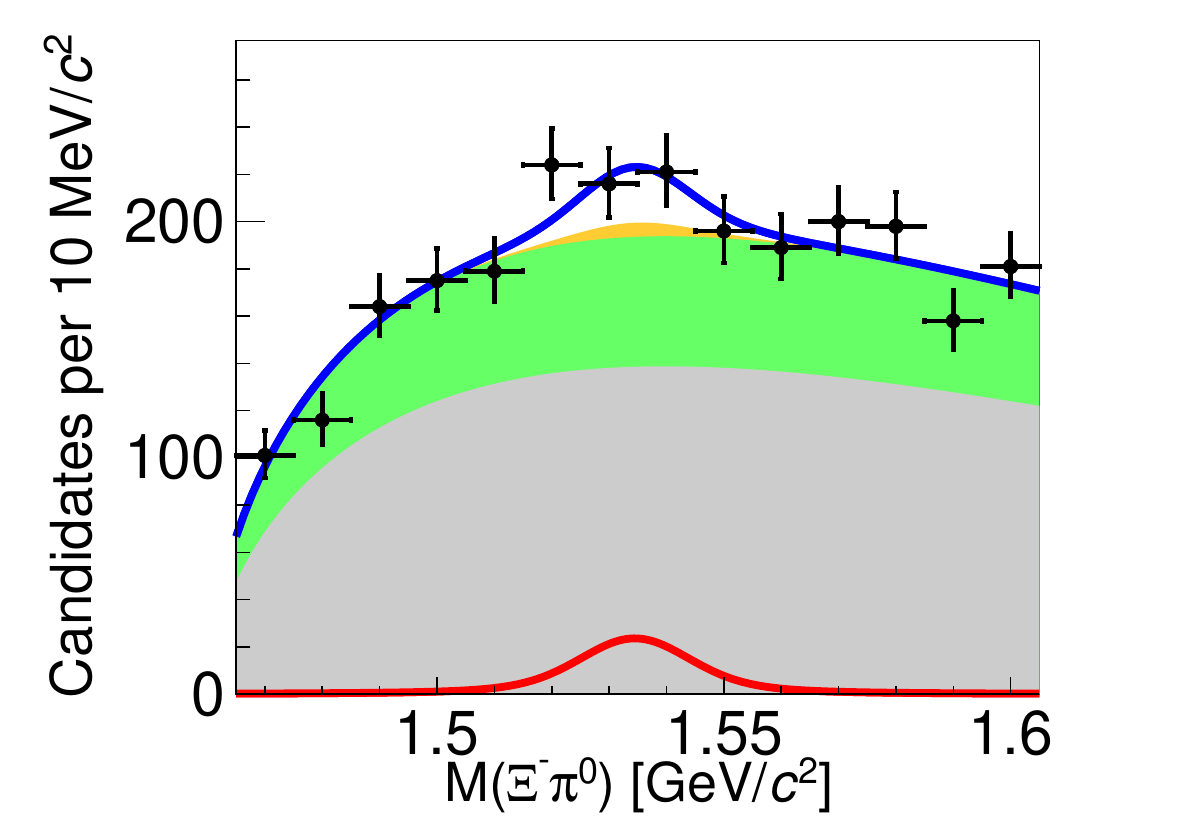}}{Belle~II}{573}{.950}
        \label{img:Xic_2model_mock_data_b2}
    \end{subfigure}
    \hfill
    \begin{subfigure}[b]{0.49\textwidth}
      \centering
        \LabeledFitPanel{\includegraphics[width=\linewidth]{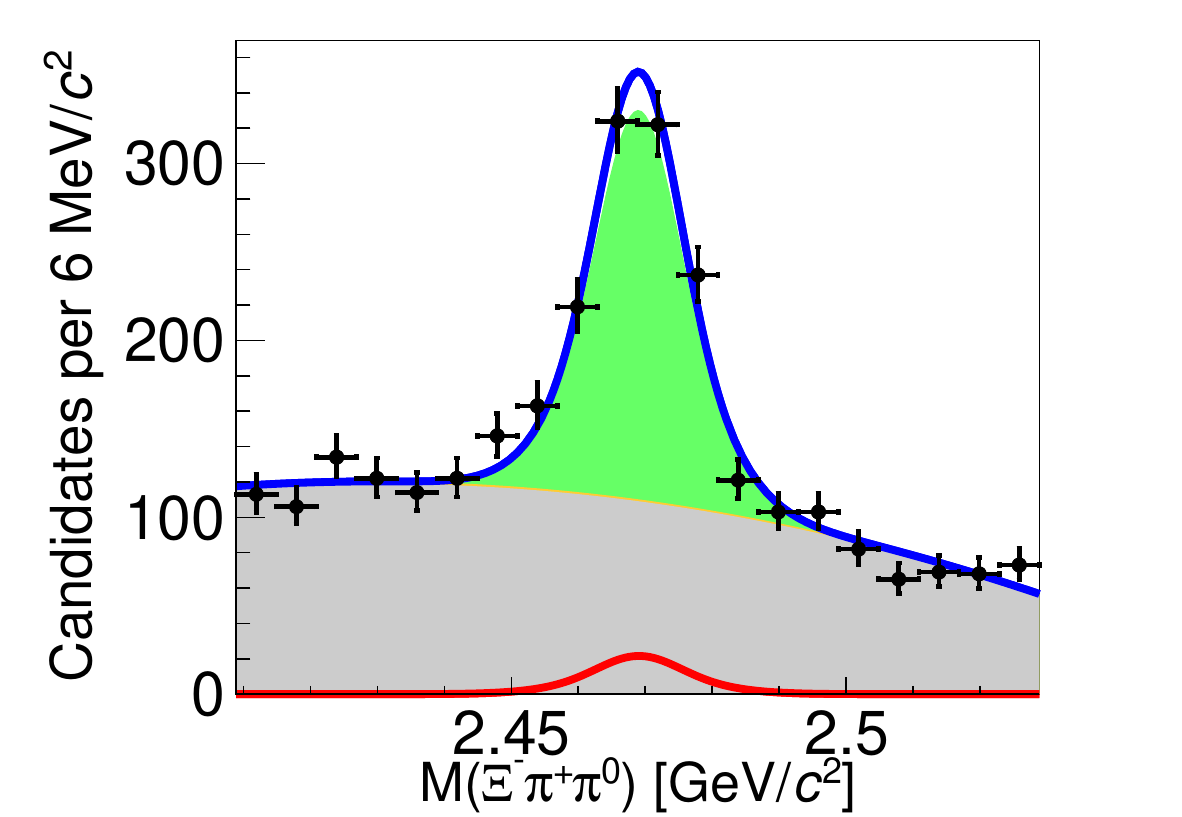}}{Belle~II}{573}{.950}
        \label{img:Xi1530_2model_mock_data_b2}
    \end{subfigure}
       \centering
    \begin{subfigure}[b]{0.49\textwidth}
      \centering
        \LabeledFitPanel{\includegraphics[width=\linewidth]{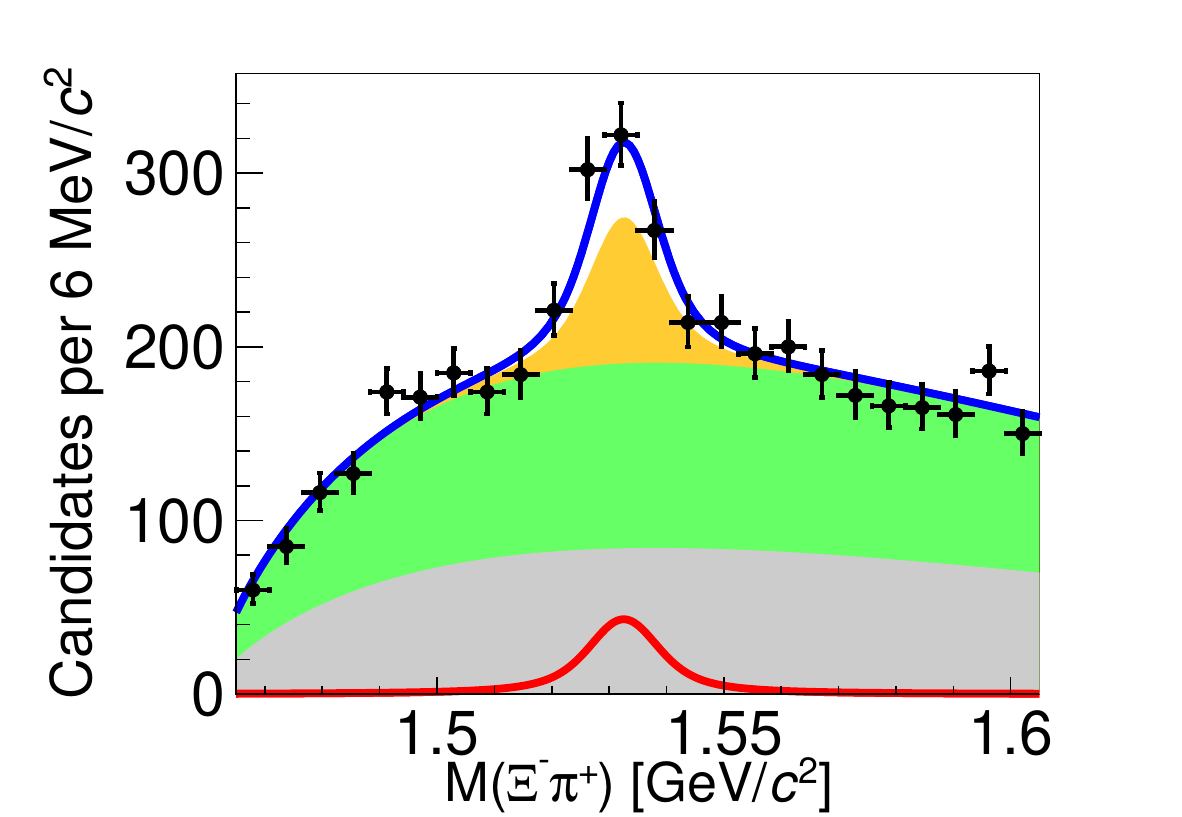}}{Belle~II}{573}{.910}
        \label{img:Xic_3model_mock_data_b2}
    \end{subfigure}
    \hfill
    \begin{subfigure}[b]{0.49\textwidth}
        \centering
        \LabeledFitPanel{\includegraphics[width=\linewidth]{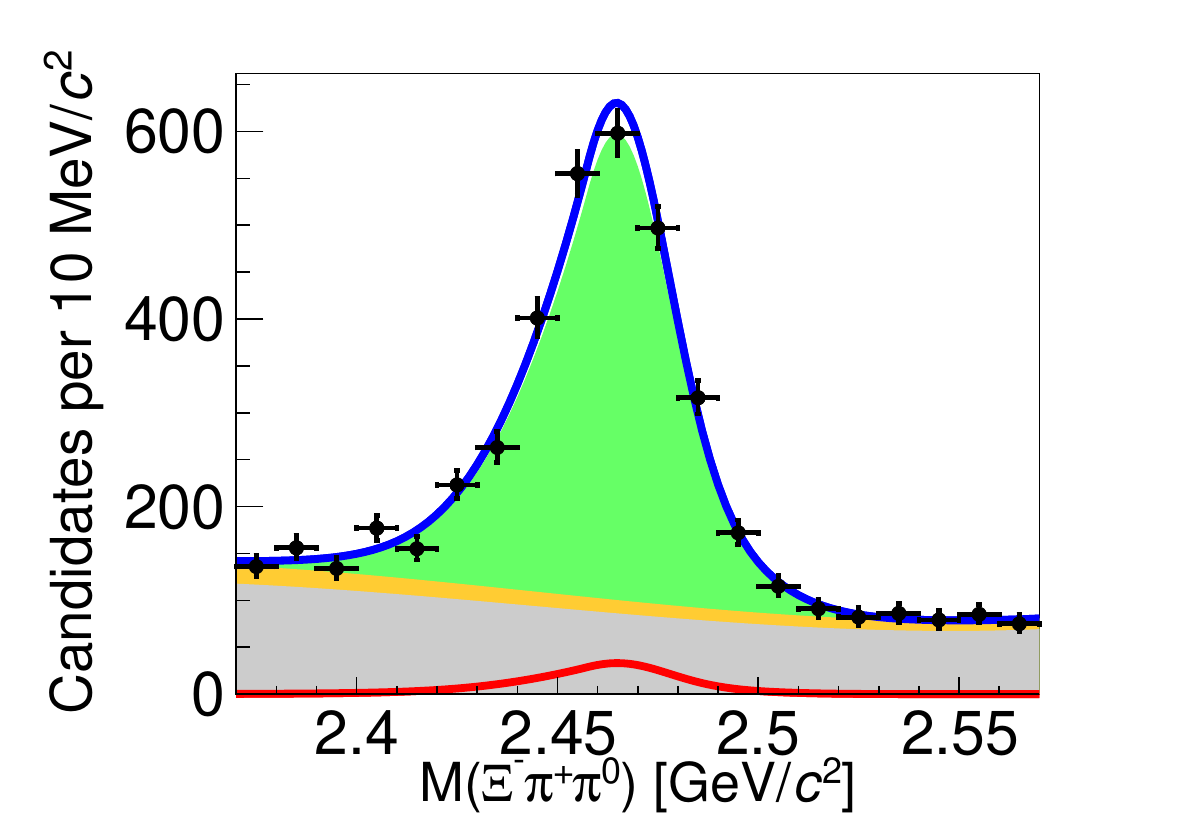}}{Belle~II}{573}{.910}
        \label{img:Xi1530_3model_mock_data_b2}
    \end{subfigure}
    \caption{\justifying
Distributions of the (left column) $M(\Xi\pi)$ and (right column)
$M(\Xi\pi\pi)$ variables in the Belle~II data sample, with fit projections
overlaid. The top, middle, and bottom rows correspond to modes 1, 2, and 3, respectively.
The legend and plotting conventions are the same as in Fig.~\ref{img:unbinned_fit_mock_data_b1}.
}
    \label{img:unbinned_fit_mock_data_b2}
\end{figure*}

Figures~\ref{img:unbinned_fit_mock_data_b1}
and~\ref{img:unbinned_fit_mock_data_b2} show the $\Xi\pi$ and $\Xi\pi\pi$
invariant-mass distributions for the three signal modes after the selection in the
Belle and Belle~II data samples. For each signal mode, we perform a simultaneous
unbinned extended maximum-likelihood fit to the two-dimensional mass distributions
of the Belle and Belle~II samples. The two-dimensional fit separates the signal from
backgrounds that peak in only one of the two invariant-mass distributions. For the signal and all
background components, the two-dimensional PDFs are the products of one-dimensional
PDFs of the two fitted masses. In MC samples, the absolute correlations between
$M(\Xi\pi)$ and $M(\Xi\pi\pi)$ are no larger than $0.05$ and have a negligible
effect on the fitted branching-fraction ratios. The signal PDF is
$S_x \times S_y$, where $S_x$ and $S_y$ describe the signal $\Xi(1530)$ and
$\Xic$, respectively.
We model $S_x$ with a Breit--Wigner (BW) function convolved with a
Crystal Ball resolution function~\cite{Oreglia1980CrystalBall}, and model $S_y$
with two Crystal Ball functions having a common mean value.
We fix all signal-shape parameters to the values obtained from a fit of the
MC samples.

The background events are categorized into three components. The
combinatorial background consists of candidates that are neither
associated with the $\Xi(1530)$ nor with the $\Xic$.
Its PDF is constructed as $P_x \times P_y$, where $P_x$ and $P_y$
describe the background shapes of the $\Xi(1530)$ and $\Xi_c^0$
candidates, respectively.
The functions $P_x$ and $P_y$ are modeled with a threshold function
and a third-order Chebyshev polynomial, respectively. The threshold function is defined as
$(x-x_{\rm th})^{a}\exp[-b(x-x_{\rm th})]$ for $x{>}x_{\rm th}$ and zero otherwise,
where $x_{\rm th}$ is the kinematic threshold and $a$ and $b$ are shape parameters.
The $\Xi(1530)$-peaking background has PDF $S_x\times P_y$ and contains
candidates from genuine $\Xi(1530)$ production not associated with a $\Xi_c^0$; it therefore peaks
only in $M(\Xi\pi)$. The $\Xi_c^0$-peaking background has PDF $P_x\times S_y$, is dominated by
 $\Xi_c^0\to\Xi\rho$ and $\Xi_c^0\to\Xi\pi\pi$ decays, and peaks only in $M(\Xi\pi\pi)$.
The background yields are allowed to vary independently between the Belle
and Belle~II samples.

For a signal mode $m$, we define the relative branching fraction
\begin{equation}
R_m^{\mathrm{exp}} \equiv
\frac{\mathcal{B}(\Xi_c^0\to m)}{\mathcal{B}(\Xi_c^0\to\Xi^-\pi^+)}
=
\frac{N_m^{\mathrm{exp}}}{N_{\rm norm}^{\mathrm{exp}}}
\frac{\epsilon_{\rm norm}^{\mathrm{exp}}}{\epsilon_m^{\mathrm{exp}}}\,
\Pi_m ,
\label{eq:relativeBF_experiment}
\end{equation}
where $N_m^{\mathrm{exp}}$ and $\epsilon_m^{\mathrm{exp}}$ are the signal
yield and reconstruction efficiency for mode $m$, respectively, and
$\epsilon_{\rm norm}^{\mathrm{exp}}$ is the normalization-mode efficiency. The factor
$\Pi_m=\mathcal{B}_{\rm norm}^{\rm sub}/\mathcal{B}_m^{\rm sub}$ is the
ratio of the products of the intermediate-state branching fractions in
the normalization and signal decay chains. The values of the intermediate
branching fractions are taken from Ref.~\cite{ParticleDataGroup:2022pth}.
We assume the branching fraction for \(\Xi(1530)\to\Xi\pi\) to be
100\%~\cite{ParticleDataGroup:2022pth}. We weight the squared isospin
Clebsch--Gordan coefficients by $p^3$ for the $P$-wave decay, where $p$ is
the daughter momentum in the $\Xi(1530)$ rest frame calculated using the
physical masses~\cite{ParticleDataGroup:2022pth}.
The resulting fractions for
$\Xi(1530)^-\to\Xi^0\pi^-$, $\Xi(1530)^-\to\Xi^-\pi^0$, and
$\Xi(1530)^0\to\Xi^-\pi^+$ are $0.6850$, $0.3150$, and $0.6142$, respectively.
The first two values are consistent with the absolute branching fractions reported by BESIII~\cite{BESIII:2026Xi1530}, while no direct measurement of $\mathcal{B}(\Xi(1530)^0 \to\Xi^-\pi^+)$ is available.
Including the subsequent hyperon and $\pi^0$ decays gives $\Pi_1=1.4828$, $\Pi_2=3.2123$, and $\Pi_3=1.6476$.
We {\color{black}parametrize} the signal yields using Eq.~(\ref{eq:relativeBF_experiment}) and
fix the {\color{black}normalization} yields to the values obtained from the {\color{black}normalization}-mode fits.
The statistical uncertainties of the fixed normalization-mode yields are
propagated through pseudoexperiments and included in the statistical uncertainties
of $R_m$.
In the simultaneous fit, we impose
$R_m^{\rm Belle}=R_m^{\rm Belle\,II}\equiv R_m$, so the two experiments share a
common branching-fraction ratio.

Figures~\ref{img:unbinned_fit_mock_data_b1}
and~\ref{img:unbinned_fit_mock_data_b2} show the fit projections for the Belle and
Belle~II samples, respectively.
The measured branching-fraction ratios, fitted signal yields, and signal
significances are summarized in Table~\ref{tab:xic0_yield_eff}.

We calculate the statistical significance as
$\sqrt{-2\ln(L_{0}/L_{\max})}$, where $L_{\max}$ is the maximum likelihood with the
signal contribution allowed to vary and $L_0$ is the likelihood with the signal
branching fraction fixed to zero and all remaining free parameters profiled.
After accounting for systematic uncertainties by repeating the significance calculation for each of the fit variations described in
Sec.~\ref{sec:sys} and taking the smallest resulting value, modes~1, 2,
and~3 have signal significances of ${>}10\sigma$, $3.2\sigma$, and $6.6\sigma$, respectively.

We also perform separate fits to the Belle and Belle~II data samples using the same
fit components as those employed in the simultaneous fit. The ratios of the
corresponding results are
$R_m^{\rm Belle}/R_m^{\rm Belle~II}
=0.9\pm0.2\,(\text{stat.}), 1.4\pm0.9\,(\text{stat.}), \text{and }1.3\pm0.4\,(\text{stat.})$
for modes 1, 2, and 3, respectively.
All three ratios are consistent with unity.

\begin{table*}[htbp]
\centering
\caption{\justifying
Fitted signal yields, relative branching fractions, and signal significances
for the three signal reconstruction modes.
For each mode, we quote the smallest signal significance obtained over the fit variations
described in Sec.~\ref{sec:sys}.
The first and second uncertainties on $R_m$ are statistical and systematic, respectively.
}
\label{tab:xic0_yield_eff}
\begin{tabular}{lccc}
\toprule
\toprule
& Mode 1 & Mode 2 & Mode 3 \\
\midrule
Signal yield & $420\pm30$ & $175\pm54$ & $524\pm70$ \\
$R_m(\%)$ & $11.0\pm0.8\pm0.6$ & $9.5\pm3.0\pm0.9$ & $5.8\pm0.8\pm0.4$ \\
Signal significance & ${>}10\sigma$ & $3.2\sigma$ & $6.6\sigma$ \\
\bottomrule
\bottomrule
\end{tabular}
\end{table*}

We combine the mode~1 and mode~2 results using the method
described in Refs.~\cite{DAgostini:1994zf,Lyons:1988rp,Valassi:2003mu}.
The particle identification (PID) and neutral-pion reconstruction uncertainties are treated as fully
correlated. The statistical and fit uncertainties associated with the common
normalization mode are included only once to avoid double counting, while the
remaining statistical, finite-sample, and mode-specific fit uncertainties are
treated as uncorrelated.
The resulting branching-fraction ratio is estimated to be
\begin{equation}
{\frac{\mathcal{B}(\Xic\to\Xii\pi^+)}{\mathcal{B}(\Xic\to\Xi^-\pi^+)}
=(10.8\pm0.8\,(\mathrm{stat.})\pm0.5\,(\mathrm{sys.}))\%.
\label{eq:combined_charged_ratio}
}\end{equation}

\section{Systematic uncertainties}
\label{sec:sys}

The sources of systematic uncertainties for the branching-fraction ratio
measurements include those related to the detection efficiency,
the finite MC sample sizes, and the fit procedure.
The systematic uncertainties are summarized in
Table~\ref{tab:System_uncertainties}, where the total uncertainty is obtained by
adding the contributions from individual sources in quadrature.

\begin{table*}[htbp]
\centering
\caption{\justifying
    Fractional systematic uncertainties (\%) on the relative branching fractions
from different sources.
Modes~1 and~2 measure the same ratio,
$\mathcal{B}(\Xic\to\Xii\pi^+)/\mathcal{B}(\Xic\to\Xi^-\pi^+)$,
through different $\Xi(1530)^-$ decay channels. Mode~3 measures the corresponding ratio
for $\Xi_c^0\to\Xi(1530)^0\pi^0$.
}
\label{tab:System_uncertainties}
\begin{tabular}{lcccccc}
\toprule
\toprule
\multicolumn{7}{c}{Systematic uncertainty [\%]} \\
\midrule
 Source &
\multicolumn{2}{c}{Mode 1} &
\multicolumn{2}{c}{Mode 2} &
\multicolumn{2}{c}{Mode 3}\\
\cmidrule(r){2-3} \cmidrule(r){4-5} \cmidrule(r){6-7}
& Belle & Belle II & Belle & Belle II & Belle & Belle II \\
\midrule
Tracking  & --- & --- & --- & --- & 0.5 & 0.8 \\
PID                  & 1.4 & 0.9 & 1.1 & 0.8 & 1.0 & 0.7 \\
$\pi^0$ reconstruction & 2.3 & 4.3 & 2.3 & 6.2 & 2.2 & 1.9 \\
MC sample size         & 0.9 & 0.7 & 0.8 & 0.8 & 0.5 & 0.5 \\
Signal decay model & \multicolumn{2}{c}{0.9} & \multicolumn{2}{c}{0.7} & \multicolumn{2}{c}{1.0} \\
Fit uncertainty      & \multicolumn{2}{c}{ 5.1 }& \multicolumn{2}{c}{ 9.3} & \multicolumn{2}{c}{6.7} \\
\midrule
Total             & \multicolumn{2}{c}{ 5.8 }& \multicolumn{2}{c}{  9.8} & \multicolumn{2}{c}{7.1} \\
\bottomrule
\bottomrule
\end{tabular}
\end{table*}

The detection efficiencies obtained from simulations are corrected using
multiplicative data-to-simulation ratios derived from data control samples,
and the uncertainties on these correction factors are taken as systematic
uncertainties. These uncertainties include contributions from tracking, PID,
and $\pi^0$ reconstruction.

\par The tracking-efficiency corrections are obtained from control samples of
$\bar{B}^{0}\to D^{*+}(\to D^{0}\pi^{+})\pi^{-}$ at
Belle~\cite{Meier2023SlowPion} and
Belle~II~\cite{Adachi2023SlowPion}. Since modes~1 and~2 and the
normalization mode have the same charged particles in the final states, with similar
momentum distributions, the tracking-efficiency corrections and uncertainties cancel
in the branching-fraction ratios. Since mode~3 has a low-momentum $\pi^+$ with a
momentum distribution significantly different from that of the high-momentum $\pi^+$
in the normalization mode, we evaluate a noncanceling tracking uncertainty for mode~3.
The corrections for the PID efficiencies are obtained from control samples
of $D^{*} \to D^{0}(\to K^{-}\pi^{+})\pi$ decays at Belle and Belle~II.
The corrections for the $\pi^{0}$ reconstruction efficiency are obtained using
$\tau \to \pi^{-}\pi^{0}\nu_{\tau}$ events at Belle and
$\tau \to h\pi^{0}\nu_{\tau}$ events at Belle~II.
Neutral-pion reconstruction is the dominant detection-efficiency
uncertainty. The $\pi^0$ candidates in modes~1 and~2 generally have lower
momenta than those in mode~3. Because the neutral-pion efficiency corrections
for Belle and Belle~II have different momentum dependences, their uncertainties
differ more substantially in modes~1 and~2, whereas they are comparable in
mode~3.

We reweight the simulated signal samples to reproduce the efficiency-corrected $x_p$
distribution measured in the normalization mode. This distribution is obtained by fitting the
$M(\Xi^-\pi^+)$ spectrum in each $x_p$ bin and correcting the fitted yield for the efficiency in that bin.
The uncertainty associated with the $x_p$ correction is
negligible in this analysis.

To assess the signal-decay-model dependence of the reconstruction
efficiency, we compare signal MC samples generated with a phase-space model
with those generated using a benchmark helicity model. The benchmark model
incorporates the $\Xi(1530)$ decay-angle distribution and the spin correlations
in the subsequent $\Xi$ and $\Lambda$ decays. The normalized pion
helicity-angle distribution is
  $\frac{1}{N}\frac{dN}{d\cos\theta_{\Xi(1530)}}
  = \frac{1+3\cos^{2}\theta_{\Xi(1530)}}{4}$~\cite{JacobWick:1959},
where $\theta_{\Xi(1530)}$ is the angle, in the $\Xi(1530)$ rest
frame, between the pion momentum and the direction opposite to the
$\Xi_c^0$ momentum. The normalized proton helicity-angle distribution is
given by
  $\frac{1}{N}\frac{dN}{d\cos\theta_{p}}
  = \frac{1+\alpha_{\Xi}\alpha_{\Lambda}\cos\theta_{p}}{2}$~\cite{BESIII:2022Xi},
where $\theta_p$ is the angle, in the $\Lambda$ rest frame, between
the proton momentum and the direction opposite to the $\Xi$ momentum. The
values of $\alpha_{\Lambda}$ and $\alpha_{\Xi^0}$ are taken from the
Particle Data Group~\cite{ParticleDataGroup:2022pth}, and that of $\alpha_{\Xi^-}$ is taken
from BESIII~\cite{BESIII:2022Xi}.
The relative differences in reconstruction efficiency between the
benchmark helicity and phase-space models are $0.9\%$, $0.7\%$, and $1.0\%$
for modes~1, 2, and~3, respectively. These values are assigned as
signal-decay-model systematic uncertainties.

We examine possible interference effects in mode~1. We obtain the
$\Xi(1530)$ spectrum in the $\Xic$ signal region by subtracting the $\Xic$
sideband events normalized to the signal region. We fit this spectrum with a model
in which the $\Xi(1530)$ signal interferes with a nonresonant component
and find no significant interference. As a cross-check, we compare the
efficiency-corrected $\Xi(1530)$ helicity-angle distributions below and above the
resonance peak and find them statistically compatible. We therefore neglect the
interference effect.

To assess the effect of candidate selection, we repeat the measurement with one candidate
chosen at random in each event. The relative changes in the branching-fraction ratios are below
$0.1\%$ for all three modes. We therefore neglect this uncertainty.

The statistical uncertainty on each efficiency due to the finite MC sample size
is assigned as a systematic uncertainty.

The uncertainties due to the fit procedure are determined from the change
in the common branching-fraction ratio $R_m$ between the nominal
fit and each modified fit, including:
~(1)~changing the fit range by $\pm 10\%$;
(2)~changing the order of the Chebyshev polynomial used to describe the background;
and (3)~accounting for potential differences in the signal resolution
between data and simulation by multiplying the width parameters of
the nominal signal PDF by scale factors that are allowed to float in the fit.
Owing to the relatively low signal significance of mode 2, its scale factor
cannot be reliably determined from the fit and is therefore fixed,
in turn, to the corresponding values obtained for modes 1 and 3.
For each signal mode, the uncertainties from the three fit variations are evaluated separately, and
the larger absolute value of the changes obtained with the positive and
negative variations is assigned as the associated systematic uncertainty.
The three contributions are added in quadrature to obtain the total
systematic uncertainty associated with the fit procedure.
Among the three contributions, the uncertainty due to the background fit function is dominant.
The fit-related systematic uncertainty on the normalization mode yield
is evaluated using the same procedure.

As a check of the fixed signal-shape parameters, we repeat the data fits with
the signal peak-position parameters allowed to float. The
resulting relative changes in the branching-fraction ratios are below $0.1\%$
for all three modes and are therefore negligible. The uncertainty associated with the $\Xi(1530)$
natural-width parameter in the fit is covered by the signal-width scale variations used
in the fit study.

Because the decay $\Lambda\to p\pi^-$ occurs in both the signal and
normalization decay chains, its branching fraction cancels algebraically in the
branching-fraction ratios. The propagated uncertainties from the
$\Xi^-$, $\Xi^0$, and $\pi^0$ branching fractions are smaller than $0.1\%$
and are neglected.
The $18.9\%$ uncertainty on
$\mathcal{B}(\Xi_c^{0} \to \Xi^{-}\pi^{+})$ is treated as an independent systematic
uncertainty in the measurements of the absolute branching fractions.

\par\vspace{0.85\baselineskip}
\section{Summary}

We report the first observations of the decays
$\Xi_c^0\to\Xii\pi^+$ and $\Xi_c^0\to\Xin\pi^0$ using the combined Belle and
Belle~II data samples corresponding to a total integrated luminosity of approximately $1.56~\mathrm{ab}^{-1}$.
We measure the branching-fraction ratios relative to $\Xi_c^0\to\Xi^-\pi^+$ to be
\begin{equation}
    \frac{\mathcal{B}(\Xic \to \Xii\pip)}{\mathcal{B}(\Xic \to \Xi^{-}\pi^{+})}
= (10.8\pm0.8~(\text{stat.})\pm0.5~(\text{sys.}))\%,\quad
\end{equation}
\begin{equation}
    \frac{\mathcal{B}(\Xic \to \Xin \pi^0)}{\mathcal{B}(\Xic \to \Xi^{-}\pi^{+})}
= (5.8 \pm 0.8~(\text{stat.}) \pm 0.4\,(\text{sys.}))\%.
\end{equation}
Using $\mathcal{B}(\Xi_c^0 \to \Xi^- \pi^+) = (1.43 \pm 0.27)\%$~\cite{ParticleDataGroup:2022pth},
we obtain the absolute branching fractions
\begin{widetext}
 \begin{align}
\mathcal{B}(\Xic \to \Xii\pip)
&= (1.55 \pm 0.12\,(\text{stat.}) \pm 0.08\,(\text{sys.}) \pm 0.30\,(\text{norm.})) \times 10^{-3},
\label{eq:final_absolute_charged}\\
\mathcal{B}(\Xic \to \Xin \pi^0)
&= (8.2 \pm 1.2\,(\text{stat.}) \pm 0.6\,(\text{sys.}) \pm 1.6\,(\text{norm.})) \times 10^{-4}.
\label{eq:final_absolute_neutral}
\end{align}
\end{widetext}
The ratio $\mathcal{B}(\Xi_c^0\to\Xii\pi^+)/
\mathcal{B}(\Xi_c^0\to\Xin\pi^0)=1.86 \pm0.29~(\text{stat.})\pm 0.15~(\text{sys.})$, is consistent with 2, in agreement with the
expectation based on approximate isospin symmetry.

\begin{figure}[htbp]
    \centering

        \centering
        \includegraphics[width=\linewidth]{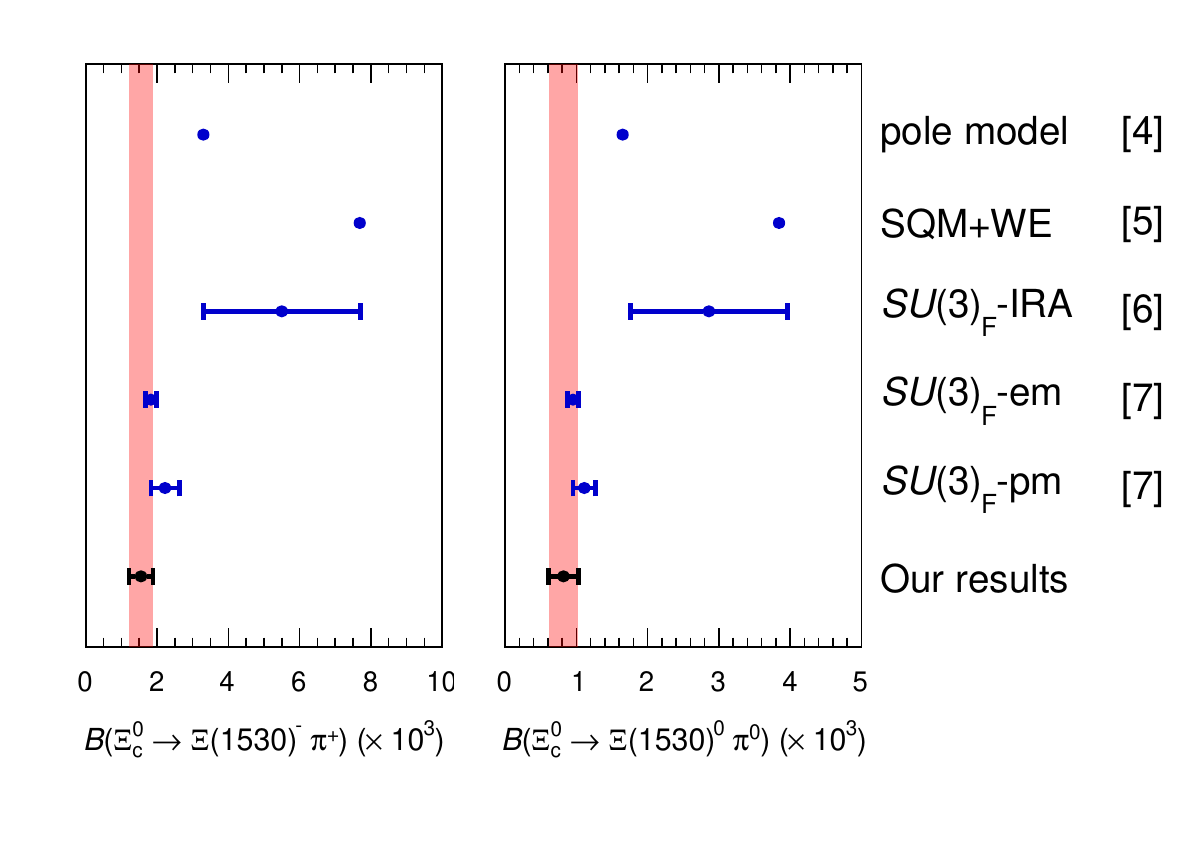}
    \caption{\justifying
Comparison of the measured
$\mathcal{B}(\Xi_c^{0} \to \Xii\pip)$ and
$\mathcal{B}(\Xi_c^{0} \to \Xin\pi^{0})$
with theoretical calculations~\cite{xu1992nonleptonic,korner1992exclusive,sharma19973,geng2019charmed}.
Markers with error bars represent central values and their uncertainties. The
Xu--Kamal pole-model uncertainties are smaller than the plotted marker size.
The black markers denote the results
of this study, and the red vertical bands show their $1\sigma$ intervals.}
     \label{img:Theory_Experiment}
\end{figure}

Figure~\ref{img:Theory_Experiment} shows a comparison of the measured branching fractions
with the theoretical calculations listed in
Table~\ref{tab:predictions_models}.
Both measured branching fractions are below the central values of all predictions in
Table~\ref{tab:predictions_models}. The predictions of the two $SU(3)_F$ schemes in
Ref.~\cite{geng2019charmed} are closest to the measured values.
By directly comparing the ratio
$R \equiv \mathcal{B}(\Xi_c^0 \to \Xi(1530)^-\pi^+)/
\mathcal{B}(\Xi_c^0 \to \Xi^-\pi^+)$
to cancel the normalization uncertainty in Ref.~\cite{geng2019charmed},
the predicted values of $12.8\%$ ($\mathrm{SU}(3)_F$-em) and
$15.6\%$ ($\mathrm{SU}(3)_F$-pm) are consistent with our measured
value of $(10.8 \pm 0.8\,(\mathrm{stat.}) \pm 0.5\,(\mathrm{sys.}))\%$.
These measurements provide important experimental constraints for
distinguishing among different theoretical descriptions of nonleptonic weak
decays of charmed baryons.

\section*{ACKNOWLEDGMENTS}
This work, based on data collected using the Belle II detector, which was built and commissioned prior to March 2019,
and data collected using the Belle detector, which was operated until June 2010,
was supported by
Higher Education and Science Committee of the Republic of Armenia Grant No.~23LCG-1C011;
Australian Research Council and Research Grants
No.~DP200101792,
No.~DP210101900,
No.~DP210102831,
No.~DE220100462,
No.~LE210100098,
and
No.~LE230100085;
Austrian Federal Ministry of Education, Science and Research,
Austrian Science Fund (FWF) Grants
DOI:~10.55776/PAT1836324,
DOI:~10.55776/PAT1823724,
and
DOI:~10.55776/PAT3412626;
Natural Sciences and Engineering Research Council of Canada, Digital Research Alliance of Canada, and Canada Foundation for Innovation;
National Key R\&D Program of China under Contract No.~ 2022YFA1601903,
No.~2024YFA1610503,
and
No.~2024YFA1610504,
National Natural Science Foundation of China and Research Grants No.~11575017,
No.~11761141009,
No.~11705209,
No.~11975076,
No.~12135005,
No.~12150004,
No.~12161141008,
No.~12405099,
No.~12475093,
and No.~12335004,
and
Shandong Provincial Natural Science Foundation Project~ZR2022JQ02;
the Czech Science Foundation Grant No. 22-18469S,  Regional funds of EU/MEYS: OPJAK
FORTE CZ.02.01.01/00/22\_008/0004632
and
Charles University Grant Agency project No. 246122;
European Research Council, Seventh Framework PIEF-GA-2013-622527,
Horizon 2020 ERC-Advanced Grants No.~267104 and No.~884719,
Horizon 2020 ERC-Consolidator Grant No.~819127,
Horizon 2020 Marie Sklodowska-Curie Grant Agreement No.~700525 ``NIOBE'' and
No.~101026516,
Horizon Europe Marie Sklodowska-Curie Staff Exchange project JENNIFER3 Grant Agreement No.~101183137 (European grants),
and
Horizon 2020 ERC Starting Grant No.~947006 ``InterLeptons'';
L’Institut National de Physique Nucl\'eaire et de Physique des
Particules (IN2P3) du CNRS under Project Identification No.
CNRS-IN2P3-14-PP-033
and L’Agence Nationale de la Recherche (ANR) under Grant~Nos.~\mbox{ANR-23-CE31-0018} and ANR-25-CE31-1333 (France);
BMFTR, DFG, HGF, MPG, the Excellence Cluster Color meets Flavor, and AvH Foundation (Germany);
Department of Atomic Energy under Project Identification No.~RTI 4002,
Department of Science and Technology,
and
UPES SEED funding programs
No.~UPES/R\&D-SEED-INFRA/17052023/01 and
No.~UPES/R\&D-SOE/20062022/06 (India);
Israel Science Foundation Grant No.~2476/17,
U.S.-Israel Binational Science Foundation Grant No.~2016113, and
Israel Ministry of Science Grant No.~3-16543;
Istituto Nazionale di Fisica Nucleare and the Research Grants BELLE2,
and
the ICSC – Centro Nazionale di Ricerca in High Performance Computing, Big Data and Quantum Computing, funded by European Union – NextGenerationEU;
Japan Society for the Promotion of Science, Grant-in-Aid for Scientific Research Grants
No.~16H03993,
No.~16H06492,
No.~16K05323,
No.~17H01133,
No.~17H05405,
No.~18K03621,
No.~18H03710,
No.~18H05226,
No.~19H00682,
No.~20H05850,
No.~20H05858,
No.~22H00144,
No.~22K14056,
No.~22K21347,
No.~23H05433,
No.~26220706,
No.~26400255,
and
No.~26H02056,
Tau-Lepton Physics Research Center of Nagoya University,
and
the Ministry of Education, Culture, Sports, Science, and Technology (MEXT) of Japan;
National Research Foundation (NRF) of Korea Grants
No.~2021R1-F1A-1064008,
No.~2022R1-A2C-1003993,
No.~RS-2018-NR031074,
No.~RS-2021-NR060129,
No.~RS-2024-00354342,
No.~RS-2025-02219521,
No.~RS-2026-25471491,
No.~RS-2026-25480677,
and
No.~RS-2026-25486791,
Radiation Science Research Institute,
Foreign Large-Size Research Facility Application Supporting project,
the Global Science Experimental Data Hub Center, the Korea Institute of Science and
Technology Information (K26L1M2C3)
and
KREONET/GLORIAD;
Universiti Malaya RU grant, Akademi Sains Malaysia, and Ministry of Education Malaysia;
Frontiers of Science Program Contracts
No.~FOINS-296,
No.~CB-221329,
No.~CB-236394,
No.~CB-254409,
and
No.~CB-180023, and SEP-CINVESTAV Research Grant No.~237 (Mexico);
the Polish Ministry of Science and Higher Education and the National Science Center;
the Ministry of Science and Higher Education of the Russian Federation
and
the HSE University Basic Research Program, Moscow;
University of Tabuk Research Grants
No.~S-0256-1438 and No.~S-0280-1439 (Saudi Arabia);
Slovenian Research Agency and Research Grants
No.~J1-50010
and
No.~P1-0135;
Basque Government through grant IT1977-26, \mbox{Ikerbasque}, Basque Foundation for Science,
State Agency for Research of the Spanish Ministry of Science, Innovation and Universities (MICIU/AEI) through
Grant~Nos.~PID2022-136510NB-C33, PID2025-174203NB-I00, and the Severo Ochoa project CEX2023-001292-S,
State Secretariat for  Telecommunications and Digital Infrastructure with reference TSI-069100-2023-0012, Spain;
the Swiss National Science Foundation;
the Knut and Alice Wallenberg Foundation (Sweden), Contracts No.~2021.0174, No.~2021.0299, and No.~2023.0315;
National Science and Technology Council,
and
Ministry of Education (Taiwan);
Thailand Center of Excellence in Physics;
TUBITAK ULAKBIM (Turkey);
the Science and Technology Facilities Council and the Royal Society of
the United Kingdom;
National Research Foundation of Ukraine, Project No.~2020.02/0257,
and
Ministry of Education and Science of Ukraine;
the U.S. National Science Foundation and Research Grants
No.~PHY-1913789
and
No.~PHY-2412002,
and the U.S. Department of Energy and Research Awards
No.~DE-AC06-76RLO1830,
No.~DE-SC0007983,
No.~DE-SC0009824,
No.~DE-SC0009973,
No.~DE-SC0010007,
No.~DE-SC0010073,
No.~DE-SC0010118,
No.~DE-SC0010504,
No.~DE-SC0011784,
No.~DE-SC0012704,
No.~DE-SC0019230,
No.~DE-SC0024505,
No.~DE-SC0026613,
No.~DE-SC0026215,
No.~DE-SC0022350,
No.~DE-SC0023470;
and
the Vietnam Academy of Science and Technology (VAST) under Grant
No.~DL0000.05/26-27.

These {acknowledgments} are not to be interpreted as an endorsement of any statement made
by any of our institutes, funding agencies, governments, or their representatives.

We thank the {SuperKEKB and the KEKB teams} for delivering high-luminosity collisions;
the KEK cryogenics group for the efficient operation of the detector solenoid magnet and IBBelle on site;
the KEK Computing Research Center for on-site computing support; the NII for SINET6 network support;
and the raw-data centers hosted by BNL, DESY, GridKa, IN2P3, INFN,
{PNNL/EMSL,}
and the University of Victoria.

\section*{DATA AVAILABILITY}
The full Belle and Belle~II data are not publicly available.
The collaboration will consider requests for access to the data that support this article.

\newpage

\addcontentsline{toc}{section}{References}
\bibliographystyle{apsrev4-2}
\makeatletter
\immediate\write\@auxout{\string\citation{apsrev42Control}}
\makeatother
\bibliography{reference}

%apsrev4-2.bst 2019-01-14 (MD) hand-edited version of apsrev4-1.bst
%Control: key (0)
%Control: author (8) initials jnrlst
%Control: editor formatted (1) identically to author
%Control: production of article title (0) allowed
%Control: page (0) single
%Control: year (1) truncated
%Control: production of eprint (0) enabled
\begin{thebibliography}{37}%
\makeatletter
\providecommand \@ifxundefined [1]{%
 \@ifx{#1\undefined}
}%
\providecommand \@ifnum [1]{%
 \ifnum #1\expandafter \@firstoftwo
 \else \expandafter \@secondoftwo
 \fi
}%
\providecommand \@ifx [1]{%
 \ifx #1\expandafter \@firstoftwo
 \else \expandafter \@secondoftwo
 \fi
}%
\providecommand \natexlab [1]{#1}%
\providecommand \enquote  [1]{``#1''}%
\providecommand \bibnamefont  [1]{#1}%
\providecommand \bibfnamefont [1]{#1}%
\providecommand \citenamefont [1]{#1}%
\providecommand \href@noop [0]{\@secondoftwo}%
\providecommand \href [0]{\begingroup \@sanitize@url \@href}%
\providecommand \@href[1]{\@@startlink{#1}\@@href}%
\providecommand \@@href[1]{\endgroup#1\@@endlink}%
\providecommand \@sanitize@url [0]{\catcode `\\12\catcode `\$12\catcode `\&12\catcode `\#12\catcode `\^12\catcode `\_12\catcode `\%12\relax}%
\providecommand \@@startlink[1]{}%
\providecommand \@@endlink[0]{}%
\providecommand \url  [0]{\begingroup\@sanitize@url \@url }%
\providecommand \@url [1]{\endgroup\@href {#1}{\urlprefix }}%
\providecommand \urlprefix  [0]{URL }%
\providecommand \Eprint [0]{\href }%
\providecommand \doibase [0]{https://doi.org/}%
\providecommand \selectlanguage [0]{\@gobble}%
\providecommand \bibinfo  [0]{\@secondoftwo}%
\providecommand \bibfield  [0]{\@secondoftwo}%
\providecommand \translation [1]{[#1]}%
\providecommand \BibitemOpen [0]{}%
\providecommand \bibitemStop [0]{}%
\providecommand \bibitemNoStop [0]{.\EOS\space}%
\providecommand \EOS [0]{\spacefactor3000\relax}%
\providecommand \BibitemShut  [1]{\csname bibitem#1\endcsname}%
\let\auto@bib@innerbib\@empty
%</preamble>
\bibitem [{\citenamefont {Beneke}\ \emph {et~al.}(2000)\citenamefont {Beneke}, \citenamefont {Buchalla}, \citenamefont {Neubert},\ and\ \citenamefont {Sachrajda}}]{beneke2000factorization}%
  \BibitemOpen
  \bibfield  {author} {\bibinfo {author} {\bibfnamefont {M.}~\bibnamefont {Beneke}}, \bibinfo {author} {\bibfnamefont {G.}~\bibnamefont {Buchalla}}, \bibinfo {author} {\bibfnamefont {M.}~\bibnamefont {Neubert}},\ and\ \bibinfo {author} {\bibfnamefont {C.~T.}\ \bibnamefont {Sachrajda}},\ }\bibfield  {title} {\bibinfo {title} {{QCD factorization for exclusive, non-leptonic $B$ meson decays: General arguments and the case of heavy-light final states}},\ }\href@noop {} {\bibfield  {journal} {\bibinfo  {journal} {Nucl. Phys. B}\ }\textbf {\bibinfo {volume} {591}},\ \bibinfo {pages} {313} (\bibinfo {year} {2000})}\BibitemShut {NoStop}%
\bibitem [{\citenamefont {Beneke}\ and\ \citenamefont {Neubert}(2003)}]{beneke2003qcd}%
  \BibitemOpen
  \bibfield  {author} {\bibinfo {author} {\bibfnamefont {M.}~\bibnamefont {Beneke}}\ and\ \bibinfo {author} {\bibfnamefont {M.}~\bibnamefont {Neubert}},\ }\bibfield  {title} {\bibinfo {title} {{QCD factorization for $B\to PP$ and $B\to PV$ decays}},\ }\href@noop {} {\bibfield  {journal} {\bibinfo  {journal} {Nucl. Phys. B}\ }\textbf {\bibinfo {volume} {675}},\ \bibinfo {pages} {333} (\bibinfo {year} {2003})}\BibitemShut {NoStop}%
\bibitem [{\citenamefont {Cheng}(2022)}]{cheng2022charmed}%
  \BibitemOpen
  \bibfield  {author} {\bibinfo {author} {\bibfnamefont {H.~Y.}\ \bibnamefont {Cheng}},\ }\bibfield  {title} {\bibinfo {title} {Charmed baryon physics circa 2021},\ }\href@noop {} {\bibfield  {journal} {\bibinfo  {journal} {Chin. J. Phys.}\ }\textbf {\bibinfo {volume} {78}},\ \bibinfo {pages} {324} (\bibinfo {year} {2022})}\BibitemShut {NoStop}%
\bibitem [{\citenamefont {Xu}\ and\ \citenamefont {Kamal}(1992)}]{xu1992nonleptonic}%
  \BibitemOpen
  \bibfield  {author} {\bibinfo {author} {\bibfnamefont {Q.~P.}\ \bibnamefont {Xu}}\ and\ \bibinfo {author} {\bibfnamefont {A.~N.}\ \bibnamefont {Kamal}},\ }\bibfield  {title} {\bibinfo {title} {{Nonleptonic charmed-baryon decays: $B_c\to B(3/2^+,\mathrm{decuplet})+P(0^-)$ or $V(1^-)$}},\ }\href@noop {} {\bibfield  {journal} {\bibinfo  {journal} {Phys. Rev. D}\ }\textbf {\bibinfo {volume} {46}},\ \bibinfo {pages} {3836} (\bibinfo {year} {1992})}\BibitemShut {NoStop}%
\bibitem [{\citenamefont {K{\"o}rner}\ and\ \citenamefont {Kr{\"a}mer}(1992)}]{korner1992exclusive}%
  \BibitemOpen
  \bibfield  {author} {\bibinfo {author} {\bibfnamefont {J.~G.}\ \bibnamefont {K{\"o}rner}}\ and\ \bibinfo {author} {\bibfnamefont {M.}~\bibnamefont {Kr{\"a}mer}},\ }\bibfield  {title} {\bibinfo {title} {Exclusive non-leptonic charm baryon decays},\ }\href@noop {} {\bibfield  {journal} {\bibinfo  {journal} {Z. Phys. C}\ }\textbf {\bibinfo {volume} {55}},\ \bibinfo {pages} {659} (\bibinfo {year} {1992})}\BibitemShut {NoStop}%
\bibitem [{\citenamefont {Sharma}\ and\ \citenamefont {Verma}(1997)}]{sharma19973}%
  \BibitemOpen
  \bibfield  {author} {\bibinfo {author} {\bibfnamefont {K.~K.}\ \bibnamefont {Sharma}}\ and\ \bibinfo {author} {\bibfnamefont {R.~C.}\ \bibnamefont {Verma}},\ }\bibfield  {title} {\bibinfo {title} {{$SU(3)$ flavor analysis of two-body weak decays of charmed baryons}},\ }\href@noop {} {\bibfield  {journal} {\bibinfo  {journal} {Phys. Rev. D}\ }\textbf {\bibinfo {volume} {55}},\ \bibinfo {pages} {7067} (\bibinfo {year} {1997})}\BibitemShut {NoStop}%
\bibitem [{\citenamefont {Geng}\ \emph {et~al.}(2019)\citenamefont {Geng}, \citenamefont {Liu}, \citenamefont {Tsai},\ and\ \citenamefont {Yu}}]{geng2019charmed}%
  \BibitemOpen
  \bibfield  {author} {\bibinfo {author} {\bibfnamefont {C.~Q.}\ \bibnamefont {Geng}}, \bibinfo {author} {\bibfnamefont {C.~W.}\ \bibnamefont {Liu}}, \bibinfo {author} {\bibfnamefont {T.~H.}\ \bibnamefont {Tsai}},\ and\ \bibinfo {author} {\bibfnamefont {Y.}~\bibnamefont {Yu}},\ }\bibfield  {title} {\bibinfo {title} {{Charmed baryon weak decays with decuplet baryon and $SU(3)$ flavor symmetry}},\ }\href@noop {} {\bibfield  {journal} {\bibinfo  {journal} {Phys. Rev. D}\ }\textbf {\bibinfo {volume} {99}},\ \bibinfo {pages} {114022} (\bibinfo {year} {2019})}\BibitemShut {NoStop}%
\bibitem [{\citenamefont {Takahashi}\ \emph {et~al.}(2026)\citenamefont {Takahashi} \emph {et~al.}}]{ParticleDataGroup:2022pth}%
  \BibitemOpen
  \bibfield  {author} {\bibinfo {author} {\bibfnamefont {F.}~\bibnamefont {Takahashi}} \emph {et~al.} (\bibinfo {collaboration} {Particle Data Group}),\ }\bibfield  {title} {\bibinfo {title} {Review of particle physics},\ }\href@noop {} {\bibfield  {journal} {\bibinfo  {journal} {Int. J. Mod. Phys. A}\ }\textbf {\bibinfo {volume} {41}},\ \bibinfo {pages} {2630011} (\bibinfo {year} {2026})}\BibitemShut {NoStop}%
\bibitem [{\citenamefont {Abashian}\ \emph {et~al.}(2002)\citenamefont {Abashian} \emph {et~al.}}]{BelleDetector}%
  \BibitemOpen
  \bibfield  {author} {\bibinfo {author} {\bibfnamefont {A.}~\bibnamefont {Abashian}} \emph {et~al.} (\bibinfo {collaboration} {Belle Collaboration}),\ }\bibfield  {title} {\bibinfo {title} {The {Belle} detector},\ }\href@noop {} {\bibfield  {journal} {\bibinfo  {journal} {Nucl. Instrum. Methods Phys. Res., Sect. A}\ }\textbf {\bibinfo {volume} {479}},\ \bibinfo {pages} {117} (\bibinfo {year} {2002})}\BibitemShut {NoStop}%
\bibitem [{\citenamefont {Brodzicka}\ \emph {et~al.}(2012)\citenamefont {Brodzicka} \emph {et~al.}}]{BelleAchievements}%
  \BibitemOpen
  \bibfield  {author} {\bibinfo {author} {\bibfnamefont {J.}~\bibnamefont {Brodzicka}} \emph {et~al.} (\bibinfo {collaboration} {Belle Collaboration}),\ }\bibfield  {title} {\bibinfo {title} {Physics achievements from the {Belle} experiment},\ }\href@noop {} {\bibfield  {journal} {\bibinfo  {journal} {Prog. Theor. Exp. Phys.}\ }\textbf {\bibinfo {volume} {2012}},\ \bibinfo {pages} {04D001} (\bibinfo {year} {2012})}\BibitemShut {NoStop}%
\bibitem [{\citenamefont {Kurokawa}\ \emph {et~al.}(2003)\citenamefont {Kurokawa} \emph {et~al.}}]{KEKBOverview}%
  \BibitemOpen
  \bibfield  {author} {\bibinfo {author} {\bibfnamefont {S.}~\bibnamefont {Kurokawa}} \emph {et~al.},\ }\bibfield  {title} {\bibinfo {title} {Overview of the {KEKB} accelerators},\ }\href@noop {} {\bibfield  {journal} {\bibinfo  {journal} {Nucl. Instrum. Methods Phys. Res., Sect. A}\ }\textbf {\bibinfo {volume} {499}},\ \bibinfo {pages} {1} (\bibinfo {year} {2003})}\BibitemShut {NoStop}%
\bibitem [{\citenamefont {Abe}\ \emph {et~al.}(2013)\citenamefont {Abe} \emph {et~al.}}]{KEKBAchievements}%
  \BibitemOpen
  \bibfield  {author} {\bibinfo {author} {\bibfnamefont {T.}~\bibnamefont {Abe}} \emph {et~al.},\ }\bibfield  {title} {\bibinfo {title} {Achievements of {KEKB}},\ }\href@noop {} {\bibfield  {journal} {\bibinfo  {journal} {Prog. Theor. Exp. Phys.}\ }\textbf {\bibinfo {volume} {2013}},\ \bibinfo {pages} {03A001} (\bibinfo {year} {2013})}\BibitemShut {NoStop}%
\bibitem [{\citenamefont {Akai}\ \emph {et~al.}(2018)\citenamefont {Akai} \emph {et~al.}}]{SuperKEKB}%
  \BibitemOpen
  \bibfield  {author} {\bibinfo {author} {\bibfnamefont {K.}~\bibnamefont {Akai}} \emph {et~al.} (\bibinfo {collaboration} {SuperKEKB Collaboration}),\ }\bibfield  {title} {\bibinfo {title} {{SuperKEKB} collider},\ }\href@noop {} {\bibfield  {journal} {\bibinfo  {journal} {Nucl. Instrum. Methods Phys. Res., Sect. A}\ }\textbf {\bibinfo {volume} {907}},\ \bibinfo {pages} {188} (\bibinfo {year} {2018})}\BibitemShut {NoStop}%
\bibitem [{\citenamefont {Abe}\ \emph {et~al.}(2010)\citenamefont {Abe} \emph {et~al.}}]{BelleIITDR}%
  \BibitemOpen
  \bibfield  {author} {\bibinfo {author} {\bibfnamefont {T.}~\bibnamefont {Abe}} \emph {et~al.} (\bibinfo {collaboration} {Belle II Collaboration}),\ }\href@noop {} {\emph {\bibinfo {title} {{Belle II} Technical Design Report}}},\ \bibinfo {type} {Tech. Rep.}\ \bibinfo {number} {2010-1}\ (\bibinfo  {institution} {KEK},\ \bibinfo {year} {2010})\BibitemShut {NoStop}%
\bibitem [{\citenamefont {Adachi}\ \emph {et~al.}(2025)\citenamefont {Adachi} \emph {et~al.}}]{desyLuminosity}%
  \BibitemOpen
  \bibfield  {author} {\bibinfo {author} {\bibfnamefont {I.}~\bibnamefont {Adachi}} \emph {et~al.} (\bibinfo {collaboration} {Belle II Collaboration}),\ }\bibfield  {title} {\bibinfo {title} {Measurement of the integrated luminosity of data samples collected during 2019--2022 by the {Belle II} experiment},\ }\href@noop {} {\bibfield  {journal} {\bibinfo  {journal} {Chin. Phys. C}\ }\textbf {\bibinfo {volume} {49}},\ \bibinfo {pages} {013001} (\bibinfo {year} {2025})}\BibitemShut {NoStop}%
\bibitem [{\citenamefont {Sj{\"o}strand}\ \emph {et~al.}(2001)\citenamefont {Sj{\"o}strand} \emph {et~al.}}]{sj2001ostrand}%
  \BibitemOpen
  \bibfield  {author} {\bibinfo {author} {\bibfnamefont {T.}~\bibnamefont {Sj{\"o}strand}} \emph {et~al.},\ }\bibfield  {title} {\bibinfo {title} {High-energy-physics event generation with {PYTHIA} 6.1},\ }\href@noop {} {\bibfield  {journal} {\bibinfo  {journal} {Comput. Phys. Commun.}\ }\textbf {\bibinfo {volume} {135}},\ \bibinfo {pages} {238} (\bibinfo {year} {2001})}\BibitemShut {NoStop}%
\bibitem [{\citenamefont {Jadach}\ \emph {et~al.}(2000)\citenamefont {Jadach}, \citenamefont {Ward},\ and\ \citenamefont {Wa{\c{s}}}}]{jadach2000precision}%
  \BibitemOpen
  \bibfield  {author} {\bibinfo {author} {\bibfnamefont {S.}~\bibnamefont {Jadach}}, \bibinfo {author} {\bibfnamefont {B.~F.~L.}\ \bibnamefont {Ward}},\ and\ \bibinfo {author} {\bibfnamefont {Z.}~\bibnamefont {Wa{\c{s}}}},\ }\bibfield  {title} {\bibinfo {title} {The precision {Monte Carlo} event generator {KK} for two-fermion final states in $e^+e^-$ collisions},\ }\href@noop {} {\bibfield  {journal} {\bibinfo  {journal} {Comput. Phys. Commun.}\ }\textbf {\bibinfo {volume} {130}},\ \bibinfo {pages} {260} (\bibinfo {year} {2000})}\BibitemShut {NoStop}%
\bibitem [{\citenamefont {Sj{\"o}strand}\ \emph {et~al.}(2015)\citenamefont {Sj{\"o}strand} \emph {et~al.}}]{sjostrand2015introduction}%
  \BibitemOpen
  \bibfield  {author} {\bibinfo {author} {\bibfnamefont {T.}~\bibnamefont {Sj{\"o}strand}} \emph {et~al.},\ }\bibfield  {title} {\bibinfo {title} {An introduction to {PYTHIA} 8.2},\ }\href@noop {} {\bibfield  {journal} {\bibinfo  {journal} {Comput. Phys. Commun.}\ }\textbf {\bibinfo {volume} {191}},\ \bibinfo {pages} {159} (\bibinfo {year} {2015})}\BibitemShut {NoStop}%
\bibitem [{\citenamefont {Lange}(2001)}]{lange2001evtgen}%
  \BibitemOpen
  \bibfield  {author} {\bibinfo {author} {\bibfnamefont {D.~J.}\ \bibnamefont {Lange}},\ }\bibfield  {title} {\bibinfo {title} {{The \textsc{Evtgen} particle decay simulation package}},\ }\href@noop {} {\bibfield  {journal} {\bibinfo  {journal} {Nucl. Instrum. Methods Phys. Res., Sect. A}\ }\textbf {\bibinfo {volume} {462}},\ \bibinfo {pages} {152} (\bibinfo {year} {2001})}\BibitemShut {NoStop}%
\bibitem [{\citenamefont {Barberio}\ \emph {et~al.}(1994)\citenamefont {Barberio}, \citenamefont {van Eijk},\ and\ \citenamefont {Wa{\c{s}}}}]{barberio1994photos}%
  \BibitemOpen
  \bibfield  {author} {\bibinfo {author} {\bibfnamefont {E.}~\bibnamefont {Barberio}}, \bibinfo {author} {\bibfnamefont {B.}~\bibnamefont {van Eijk}},\ and\ \bibinfo {author} {\bibfnamefont {Z.}~\bibnamefont {Wa{\c{s}}}},\ }\bibfield  {title} {\bibinfo {title} {{PHOTOS}---a universal {Monte Carlo} for {QED} radiative corrections: Version 2.0},\ }\href@noop {} {\bibfield  {journal} {\bibinfo  {journal} {Comput. Phys. Commun.}\ }\textbf {\bibinfo {volume} {79}},\ \bibinfo {pages} {291} (\bibinfo {year} {1994})}\BibitemShut {NoStop}%
\bibitem [{\citenamefont {Brun}\ \emph {et~al.}(1993)\citenamefont {Brun} \emph {et~al.}}]{brun1984geant}%
  \BibitemOpen
  \bibfield  {author} {\bibinfo {author} {\bibfnamefont {R.}~\bibnamefont {Brun}} \emph {et~al.},\ }\href@noop {} {\emph {\bibinfo {title} {{\textnormal{{\sc Geant3}}}}}},\ \bibinfo {type} {Program Library Long Writeup}\ \bibinfo {number} {W5013}\ (\bibinfo  {institution} {CERN},\ \bibinfo {year} {1993})\BibitemShut {NoStop}%
\bibitem [{\citenamefont {Agostinelli}\ \emph {et~al.}(2003)\citenamefont {Agostinelli} \emph {et~al.}}]{agostinelli2003nucl}%
  \BibitemOpen
  \bibfield  {author} {\bibinfo {author} {\bibfnamefont {S.}~\bibnamefont {Agostinelli}} \emph {et~al.} (\bibinfo {collaboration} {{{\sc Geant4} Collaboration}}),\ }\bibfield  {title} {\bibinfo {title} {{{\sc Geant4}---a simulation toolkit}},\ }\href@noop {} {\bibfield  {journal} {\bibinfo  {journal} {Nucl. Instrum. Methods Phys. Res., Sect. A}\ }\textbf {\bibinfo {volume} {506}},\ \bibinfo {pages} {250} (\bibinfo {year} {2003})}\BibitemShut {NoStop}%
\bibitem [{\citenamefont {Kuhr}\ \emph {et~al.}(2019)\citenamefont {Kuhr} \emph {et~al.}}]{Kuhr:2018lps}%
  \BibitemOpen
  \bibfield  {author} {\bibinfo {author} {\bibfnamefont {T.}~\bibnamefont {Kuhr}} \emph {et~al.} (\bibinfo {collaboration} {Belle II Framework Software Group}),\ }\bibfield  {title} {\bibinfo {title} {The {Belle II} core software},\ }\href@noop {} {\bibfield  {journal} {\bibinfo  {journal} {Comput. Softw. Big Sci.}\ }\textbf {\bibinfo {volume} {3}},\ \bibinfo {pages} {1} (\bibinfo {year} {2019})}\BibitemShut {NoStop}%
\bibitem [{\citenamefont {Gelb}\ \emph {et~al.}(2018)\citenamefont {Gelb} \emph {et~al.}}]{gelb2018b2bii}%
  \BibitemOpen
  \bibfield  {author} {\bibinfo {author} {\bibfnamefont {M.}~\bibnamefont {Gelb}} \emph {et~al.} (\bibinfo {collaboration} {Belle II Framework Software Group}),\ }\bibfield  {title} {\bibinfo {title} {{B2BII}: Data conversion from {Belle} to {Belle II}},\ }\href@noop {} {\bibfield  {journal} {\bibinfo  {journal} {Comput. Softw. Big Sci.}\ }\textbf {\bibinfo {volume} {2}},\ \bibinfo {pages} {9} (\bibinfo {year} {2018})}\BibitemShut {NoStop}%
\bibitem [{\citenamefont {Punzi}(2003)}]{punzi2003sensitivity}%
  \BibitemOpen
  \bibfield  {author} {\bibinfo {author} {\bibfnamefont {G.}~\bibnamefont {Punzi}},\ }\bibfield  {title} {\bibinfo {title} {Sensitivity of searches for new signals and its optimization},\ }\href@noop {} {\bibfield  {journal} {\bibinfo  {journal} {eConf}\ }\textbf {\bibinfo {volume} {C030908}},\ \bibinfo {pages} {MODT002} (\bibinfo {year} {2003})}\BibitemShut {NoStop}%
\bibitem [{\citenamefont {Cheema}(2024)}]{cheema2024belle2}%
  \BibitemOpen
  \bibfield  {author} {\bibinfo {author} {\bibfnamefont {P.}~\bibnamefont {Cheema}},\ }\bibfield  {title} {\bibinfo {title} {Suppressing beam background and fake photons at {Belle II} using machine learning},\ }\href@noop {} {\bibfield  {journal} {\bibinfo  {journal} {EPJ Web Conf.}\ }\textbf {\bibinfo {volume} {295}},\ \bibinfo {pages} {09035} (\bibinfo {year} {2024})}\BibitemShut {NoStop}%
\bibitem [{\citenamefont {{I. Adachi \textit{et al.} {(Belle and Belle II Collaborations)}}}()}]{belle2024measurementsbranchingfractionsxic0toxi0pi0}%
  \BibitemOpen
  \bibfield  {author} {\bibinfo {author} {\bibnamefont {{I. Adachi \textit{et al.} {(Belle and Belle II Collaborations)}}}},\ }\href {https://doi.org/10.1007/JHEP10(2024)045} {\bibinfo {title} {{Measurements of the branching fractions of $\Xi_c^0\to\Xi^0\pi^0$, $\Xi_c^0\to\Xi^0\eta$, and $\Xi_c^0\to\Xi^0\eta^{\prime}$ and asymmetry parameter of $\Xi_c^0\to\Xi^0\pi^0$}}},\ \bibinfo {howpublished} {{J. High Energy Phys. 10 (2024) 045}}\BibitemShut {NoStop}%
\bibitem [{\citenamefont {Krohn}\ \emph {et~al.}(2020)\citenamefont {Krohn} \emph {et~al.}}]{krohn2020global}%
  \BibitemOpen
  \bibfield  {author} {\bibinfo {author} {\bibfnamefont {J.-F.}\ \bibnamefont {Krohn}} \emph {et~al.} (\bibinfo {collaboration} {Belle II Analysis Software Group}),\ }\bibfield  {title} {\bibinfo {title} {Global decay chain vertex fitting at {Belle II}},\ }\href@noop {} {\bibfield  {journal} {\bibinfo  {journal} {Nucl. Instrum. Methods Phys. Res., Sect. A}\ }\textbf {\bibinfo {volume} {976}},\ \bibinfo {pages} {164269} (\bibinfo {year} {2020})}\BibitemShut {NoStop}%
\bibitem [{\citenamefont {Oreglia}(1980)}]{Oreglia1980CrystalBall}%
  \BibitemOpen
  \bibfield  {author} {\bibinfo {author} {\bibfnamefont {M.~J.}\ \bibnamefont {Oreglia}},\ }\emph {\bibinfo {title} {{A study of the reactions $\psi^{\prime}\to\gamma\gamma\psi$}}},\ \href@noop {} {Ph.D. thesis},\ \bibinfo  {school} {Stanford University} (\bibinfo {year} {1980}),\ \bibinfo {note} {appendix D}\BibitemShut {NoStop}%
\bibitem [{\citenamefont {Ablikim}\ \emph {et~al.}(2026)\citenamefont {Ablikim} \emph {et~al.}}]{BESIII:2026Xi1530}%
  \BibitemOpen
  \bibfield  {author} {\bibinfo {author} {\bibfnamefont {M.}~\bibnamefont {Ablikim}} \emph {et~al.} (\bibinfo {collaboration} {BESIII Collaboration}),\ }\bibfield  {title} {\bibinfo {title} {Measurement of the absolute branching fraction of $\xi(1530)^-\to(\xi\pi)^-$ and updated measurement of the branching fraction of $\psi(3686)\to\bar{\Xi}^{+}\xi(1530)^-+\mathrm{c.c.}$},\ }\href {https://doi.org/10.1103/fs15-qkw2} {\bibfield  {journal} {\bibinfo  {journal} {Phys. Rev. D}\ }\textbf {\bibinfo {volume} {114}},\ \bibinfo {pages} {012004} (\bibinfo {year} {2026})}\BibitemShut {NoStop}%
\bibitem [{\citenamefont {D'Agostini}(1994)}]{DAgostini:1994zf}%
  \BibitemOpen
  \bibfield  {author} {\bibinfo {author} {\bibfnamefont {G.}~\bibnamefont {D'Agostini}},\ }\bibfield  {title} {\bibinfo {title} {On the use of the covariance matrix to fit correlated data},\ }\href@noop {} {\bibfield  {journal} {\bibinfo  {journal} {Nucl. Instrum. Methods Phys. Res., Sect. A}\ }\textbf {\bibinfo {volume} {346}},\ \bibinfo {pages} {306} (\bibinfo {year} {1994})}\BibitemShut {NoStop}%
\bibitem [{\citenamefont {Lyons}\ \emph {et~al.}(1988)\citenamefont {Lyons}, \citenamefont {Gibaut},\ and\ \citenamefont {Clifford}}]{Lyons:1988rp}%
  \BibitemOpen
  \bibfield  {author} {\bibinfo {author} {\bibfnamefont {L.}~\bibnamefont {Lyons}}, \bibinfo {author} {\bibfnamefont {D.}~\bibnamefont {Gibaut}},\ and\ \bibinfo {author} {\bibfnamefont {P.}~\bibnamefont {Clifford}},\ }\bibfield  {title} {\bibinfo {title} {How to combine correlated estimates of a single physical quantity},\ }\href@noop {} {\bibfield  {journal} {\bibinfo  {journal} {Nucl. Instrum. Methods Phys. Res., Sect. A}\ }\textbf {\bibinfo {volume} {270}},\ \bibinfo {pages} {110} (\bibinfo {year} {1988})}\BibitemShut {NoStop}%
\bibitem [{\citenamefont {Valassi}(2003)}]{Valassi:2003mu}%
  \BibitemOpen
  \bibfield  {author} {\bibinfo {author} {\bibfnamefont {A.}~\bibnamefont {Valassi}},\ }\bibfield  {title} {\bibinfo {title} {Combining correlated measurements of several different physical quantities},\ }\href@noop {} {\bibfield  {journal} {\bibinfo  {journal} {Nucl. Instrum. Methods Phys. Res., Sect. A}\ }\textbf {\bibinfo {volume} {500}},\ \bibinfo {pages} {391} (\bibinfo {year} {2003})}\BibitemShut {NoStop}%
\bibitem [{\citenamefont {Meier}\ \emph {et~al.}(2023)\citenamefont {Meier} \emph {et~al.}}]{Meier2023SlowPion}%
  \BibitemOpen
  \bibfield  {author} {\bibinfo {author} {\bibfnamefont {F.}~\bibnamefont {Meier}} \emph {et~al.} (\bibinfo {collaboration} {Belle Collaboration}),\ }\bibfield  {title} {\bibinfo {title} {{First observation of $B\to\bar{D}_1(\to\bar{D}\pi^+\pi^-)\ell^+\nu_\ell$ and measurement of the $B\to\bar{D}^{(*)}\pi\ell^+\nu_\ell$ and $B\to\bar{D}^{(*)}\pi^+\pi^-\ell^+\nu_\ell$ branching fractions with hadronic tagging at {Belle}}},\ }\href {https://doi.org/10.1103/PhysRevD.107.092003} {\bibfield  {journal} {\bibinfo  {journal} {Phys. Rev. D}\ }\textbf {\bibinfo {volume} {107}},\ \bibinfo {pages} {092003} (\bibinfo {year} {2023})}\BibitemShut {NoStop}%
\bibitem [{\citenamefont {Adachi}\ \emph {et~al.}(2023)\citenamefont {Adachi} \emph {et~al.}}]{Adachi2023SlowPion}%
  \BibitemOpen
  \bibfield  {author} {\bibinfo {author} {\bibfnamefont {I.}~\bibnamefont {Adachi}} \emph {et~al.} (\bibinfo {collaboration} {Belle II Collaboration}),\ }\bibfield  {title} {\bibinfo {title} {{Determination of $|V_{cb}|$ using $\bar{B}^0\to D^{*+}\ell^-\bar{\nu}_\ell$ decays with {Belle II}}},\ }\href {https://doi.org/10.1103/PhysRevD.108.092013} {\bibfield  {journal} {\bibinfo  {journal} {Phys. Rev. D}\ }\textbf {\bibinfo {volume} {108}},\ \bibinfo {pages} {092013} (\bibinfo {year} {2023})}\BibitemShut {NoStop}%
\bibitem [{\citenamefont {Jacob}\ and\ \citenamefont {Wick}(1959)}]{JacobWick:1959}%
  \BibitemOpen
  \bibfield  {author} {\bibinfo {author} {\bibfnamefont {M.}~\bibnamefont {Jacob}}\ and\ \bibinfo {author} {\bibfnamefont {G.~C.}\ \bibnamefont {Wick}},\ }\bibfield  {title} {\bibinfo {title} {On the general theory of collisions for particles with spin},\ }\href@noop {} {\bibfield  {journal} {\bibinfo  {journal} {Ann. Phys.}\ }\textbf {\bibinfo {volume} {7}},\ \bibinfo {pages} {404} (\bibinfo {year} {1959})}\BibitemShut {NoStop}%
\bibitem [{\citenamefont {Ablikim}\ \emph {et~al.}(2022)\citenamefont {Ablikim} \emph {et~al.}}]{BESIII:2022Xi}%
  \BibitemOpen
  \bibfield  {author} {\bibinfo {author} {\bibfnamefont {M.}~\bibnamefont {Ablikim}} \emph {et~al.} (\bibinfo {collaboration} {BESIII Collaboration}),\ }\bibfield  {title} {\bibinfo {title} {Probing {CP} symmetry and weak phases with entangled double-strange baryons},\ }\href@noop {} {\bibfield  {journal} {\bibinfo  {journal} {Nature}\ }\textbf {\bibinfo {volume} {606}},\ \bibinfo {pages} {64} (\bibinfo {year} {2022})}\BibitemShut {NoStop}%
\end{thebibliography}%

\end{document}